\documentclass[pdflatex,sn-mathphys-num]{sn-jnl}% Math and Physical Sciences Numbered Reference Style

\usepackage{graphicx}%
\usepackage{multirow}%
\usepackage{amsmath,amssymb,amsfonts}%
\usepackage{amsthm}%
\usepackage{mathrsfs}%
\usepackage[title]{appendix}%
\usepackage{xcolor}%
\usepackage{textcomp}%
\usepackage{manyfoot}%
\usepackage{booktabs}%
\usepackage{algorithm}%
\usepackage{algorithmicx}%
\usepackage{algpseudocode}%
\usepackage{listings}%
\usepackage{float}%
\usepackage{placeins}%
\usepackage{hyperref}%
\usepackage{array}%
\theoremstyle{thmstyleone}%

\theoremstyle{thmstyletwo}%

\theoremstyle{thmstylethree}%

\hypersetup{
  pdftitle={Reconnection Flux and Multi-Thermal Cooling in the 2026 February 1 X8.1 Eruptive Flare: SDO, GOES, Solar Orbiter, and Aditya-L1},
  pdfauthor={Sharad C. Tripathi},
  pdfsubject={Accepted for publication in Astrophysics and Space Science; Solar flares: reconnection, magnetic flux, and EUV cooling},
  pdfkeywords={Sun: flares, Sun: magnetic reconnection, Sun: UV radiation, Sun: X-rays}
}

\makeatletter
\@remarkboxontrue
\g@addto@macro\abstractfont{\unboldmath}
\makeatother

\articletype{RESEARCH}
\received{26 September 2026}
\accepted{6 December 2026}

\begin{document}

\begin{fmremark}
\hbox to \textwidth{\hspace*{18pt}\begin{minipage}{\textwidth}
\footnotesize\noindent
\textbf{Accepted for publication in \textit{Astrophysics and Space Science}} \hfill Author's Accepted Manuscript\\
Received: 26 September 2026 / Accepted: 6 December 2026 \hfill \url{https://doi.org/10.1007/s10509-026-04680-3}\\[2pt]
\rule{\textwidth}{0.4pt}
\end{minipage}\hss}
\end{fmremark}

\title[Reconnection and Multi-Thermal Cooling in the 2026 X8.1 Flare]{Reconnection Flux and Multi-Thermal Cooling in the 2026 February 1 X8.1 Eruptive Flare: SDO, GOES, Solar Orbiter, and Aditya-L1}

\author*[1,2]{\fnm{Sharad C.} \sur{Tripathi}}\email{risingsharad@gmail.com}

\affil[1]{\orgdiv{School of Advanced Sciences and Languages (SASL)}, \orgname{VIT Bhopal University}, \orgaddress{\street{Bhopal - Indore Highway, Kothri Kalan}, \city{Sehore}, \postcode{466114}, \state{Madhya Pradesh}, \country{India}}}

\affil[2]{\orgdiv{Space Science Laboratory}, \orgname{VIT Bhopal University}, \orgaddress{\street{Bhopal - Indore Highway, Kothri Kalan}, \city{Sehore}, \postcode{466114}, \state{Madhya Pradesh}, \country{India}}}

\abstract{This study presents a coordinated multi-spacecraft analysis of magnetic reconnection flux, chromospheric ribbon dynamics, photospheric magnetic stability, and multi-thermal EUV cooling in the 2026 February 1 X8.1 eruptive solar flare (NOAA AR~14366) using SDO, GOES-18, Solar Orbiter, and Aditya-L1. SDO/AIA 1600~{\AA} ribbons expand to a deprojected area of $7301$~Mm$^2$ (net brightening $\Delta A = 3880$~Mm$^2$), tightly tracking the GOES soft X-ray heating derivative ($r = 0.807$). Ribbon motion sweeps a cumulative single-polarity radial reconnection flux of $\Phi_{\mathrm{rec,rad}} = 1.60\times10^{21}$~Mx ($\pm8.4$\% sensitivity envelope across $3\sigma\text{--}7\sigma$ thresholds; $3.20\times10^{21}$~Mx total two-polarity; $3.59\times10^{21}$~Mx cumulative), reaching a peak reconnection rate of $\dot{\Phi}_{\mathrm{max}} = 2.33\times10^{18}$~Mx\,s$^{-1}$. Photospheric SDO/HMI magnetograms demonstrate overall magnetic stability (with gradual $+3.4$\% flux variation bounded within calibration uncertainty, reaching $5.58\times10^{22}$~Mx) with strong polarity inversion line shear ($\log_{10} R_{\mathrm{rad}} = 22.50$), while a temporary $1.2$\% dip is identified as a line-profile distortion transient. Negligible bulk vertical Doppler velocity ($-0.02$~km\,s$^{-1}$) rules out strong photospheric momentum transients. GOES-18 diagnostics reveal classic chromospheric evaporation ordering: isothermal temperature peaks at $T_e = 23.19$~MK before volume emission measure ($EM = 2.515\times10^{50}$~cm$^{-3}$), yielding peak thermal energy $E_{\mathrm{th}} \approx (4.8\text{--}9.6)\times10^{30}$~erg and soft X-ray radiated energy $E_{\mathrm{SXR}} = 2.39\times10^{30}$~erg. Aditya-L1/SoLEXS 1--22~keV count rates peak at 23:56:09~UT, leading GOES flux maximum by 101~s. SDO/EVE irradiance spectra record an orderly cooling sequence radiating $(1.89\pm0.04)\times10^{30}$~erg (6--105~nm), evolving from conductive ($\tau_{\mathrm{cond}} \approx 2.8$~min) to radiative cooling ($\tau_{\mathrm{rad}} \approx 14.7$~min) and culminating in an AIA 211~{\AA} late-phase arcade at 01:41~UT. Solar Orbiter EUI (0.61~AU) and STIX confirm ribbon expansion and Neupert heating ($r = 0.920$, $+187.3$~s light-travel correction) from an oblique vantage, while GOES-18/SUVI records simultaneous multi-band EUV peaking with $+56$\% area expansion, showing high cross-correlation ($r > 0.95$) with SDO/AIA across shared passbands.}


\maketitle

\section{Introduction}\label{sec:intro}
Solar flares and coronal mass ejections (CMEs) are the most energetic manifestations of magnetic reconnection in the solar atmosphere \cite{carmichael1964,sturrock1966,hirayama1974,kopp1976,priest2002,benz2008,shibata2011,fletcher2011}. During eruptive events, free magnetic energy stored in sheared and twisted non-potential coronal magnetic fields is rapidly liberated through magnetic reconnection along an extended coronal current sheet, converting stored magnetic energy into non-thermal kinetic energy of accelerated particles, bulk hydrodynamic plasma heating, and mass motion \cite{emslie2012}. As magnetic reconnection proceeds, newly formed closed magnetic flux tubes retract downward to assemble a post-flare loop arcade, while their footpoints map into the dense lower solar atmosphere, producing pairs of bright chromospheric flare ribbons that propagate outward from the core magnetic polarity inversion line (PIL) \cite{forbes1984,qiu2007,miklenic2007,kazachenko2017}. High-resolution spectroscopic and multi-wavelength investigations of solar flares and eruptive transients demonstrate that these footpoints serve as the primary conduit for energy and momentum transfer between the reconnecting corona and the dense lower atmosphere \cite{tripathi2013apss,kayshap2021,babu2024,babu2025}. In standard two-dimensional \cite{priest2000,priest2002} and three-dimensional \cite{aulanier2010,aulanier2012,janvier2013,janvier2015} eruptive flare models, the rate at which chromospheric ribbons sweep through the underlying photospheric magnetic flux provides a direct empirical measure of the magnetic flux transfer rate through the coronal reconnection region. In 3D geometries, magnetic reconnection proceeds not only along translationally invariant sheets, but via slip-running reconnection at quasi-separatrix layers (QSLs), producing complex apparent ribbon motions and footpoint exchange \cite{aulanier2012,janvier2013}.

Concurrently, intense energy deposition by non-thermal electron beams and field-aligned thermal conduction at the ribbon footpoints drives explosive chromospheric evaporation \cite{antonucci1984,fisher1985,milligan2006}. Overpressure in the heated chromospheric plasma forces material to expand upward into the newly reconnected magnetic loops at speeds of hundreds of kilometers per second, filling the overlying arcade with dense, hot ($T > 10\text{--}30$~MK) plasma, as characterized in spectroscopic diagnostics of flare loop footpoints and lower-atmospheric plasma responses \cite{babu2024,babu2025}. This hydrodynamic process imprints a fundamental thermodynamic signature: the plasma temperature culminates during the impulsive heating phase, well before the accumulation of evaporated mass reaches its maximum emission measure \cite{garcia1994,veronig2005,white2005}. Under the Neupert effect scenario, prompt UV and transition-region enhancements scale with the beam deposition rate, so that chromospheric ribbon brightening mirrors the time derivative of the soft X-ray profile ($dF_{\mathrm{SXR}}/dt$) \cite{neupert1968,veronig2002,veronig2005}.

Following the cessation of impulsive energy release, the post-reconnection loop arcade cools through a competition between field-aligned Spitzer thermal conduction and optically thin radiative losses \cite{antiochos1978,cargill1995,cargill2004}. Thermal conduction dominates during the early, high-temperature phase, transferring thermal energy downward to maintain gentle chromospheric evaporation, while radiative losses become dominant at lower temperatures ($T \lesssim 10$~MK), producing an orderly cooling sequence where line emission peaks progressively from hot soft X-ray channels down to warm extreme-ultraviolet (EUV) passbands \cite{viall2012}. In both eruptive and confined flares, a secondary EUV late-phase peak can emerge in warm coronal lines (such as Fe\,{\sc xiv} 211~{\AA} and Fe\,{\sc xvi} 335~{\AA}) tens of minutes to hours after the soft X-ray peak without an accompanying soft X-ray enhancement, reflecting either prolonged cooling in distinct high-altitude magnetic arcades or secondary coronal reconnection \cite{woods2011,liu2013,sun2013,dai2018}.

At the lower boundary, the impact of coronal magnetic restructuring and particle deposition can induce rapid, permanent changes in photospheric magnetic shear and horizontal field strength \cite{sudol2005,petrie2012,sun2012}, as well as localized downward momentum transients or helioseismic acoustic waves (``sunquakes'') in the photosphere \cite{kosovichev1998,donea1999,alvarado2012,sharykin2015}. High-cadence photospheric vector magnetograms and Dopplergrams provide essential constraints on the extent to which flare-driven momentum and energy penetrate into the deep photosphere.

Tracking this complete coupled magnetohydrodynamic and thermodynamic cycle requires coordinated high-cadence observations spanning from the photosphere to the high-temperature corona. From near-Earth orbit, the Solar Dynamics Observatory (SDO) delivers comprehensive multi-layer coverage: the Atmospheric Imaging Assembly (AIA) monitors thermal arcade formation and ribbon kinematics across multiple UV and EUV passbands ($\log T \approx 3.7\text{--}7.3$) \cite{lemen2012,dere1997chianti,cheung2015}, the Helioseismic and Magnetic Imager (HMI) quantifies photospheric magnetic flux and Doppler dynamics \cite{scherrer2012,schrijver2007,sun2012}, and the EUV Variability Experiment (EVE) tracks Sun-as-star spectral line irradiances during flare cooling \cite{woods2012}. These spaceborne observations are complemented by operational full-disk EUV context from GOES-18/SUVI and calibrated soft X-ray radiometry from GOES-18/XRS \cite{chamberlin2009,hanser1996,seaton2018}. From the Sun-Earth L1 vantage, the Solar Low Energy X-ray Spectrometer (SoLEXS) on Aditya-L1 captures the thermal continuum and line emission in the 1--22~keV window \cite{sankara2017}. In addition, an off-Sun-Earth perspective is afforded by Solar Orbiter in the inner heliosphere, where the Extreme Ultraviolet Imager (EUI) and Spectrometer/Telescope for Imaging X-rays (STIX) provide independent multi-angle validation of ribbon growth and non-thermal energy input \cite{mueller2020,rochus2020,krucker2020}.

On 2026 February 1, NOAA Active Region 14366 (AR~14366) produced an exceptionally powerful GOES class X8.1 flare accompanied by a fast halo CME and global coronal shock wave. While high-energy non-thermal electron acceleration, thick-target transport, and relativistic hard X-ray emissions characterize the prompt particle acceleration phase, and coronal shock kinematics govern the flare--CME energy partitioning \cite{tripathi2026paper3}, the present paper specifically addresses the coronal and lower-atmospheric thermal response: determining the magnetic reconnection flux from chromospheric ribbon dynamics, quantifying the photospheric magnetic field evolution and Doppler response, tracing the thermodynamic filling of the coronal arcade, and characterizing the multi-thermal EUV cooling cascade across coordinated multi-spacecraft observations. Specifically, this study addresses three critical observational and physical knowledge gaps: (1) resolving the multi-vantage geometric ambiguity of ribbon recruitment and coronal loop stabilization by confronting near-Earth perspectives (SDO, GOES-18, Aditya-L1) with an inner-heliospheric vantage from Solar Orbiter (EUI and STIX at $0.61$~AU); (2) quantifying the magnetic reconnection flux, peak reconnection rate, and photospheric magnetic stability in an extreme X8.1 eruptive event with rigorous segmentation threshold sensitivity testing and deprojection bounds; and (3) tracking the complete thermodynamic energy cycle---from impulsive chromospheric heating and hydrodynamic evaporation through conductive/radiative decay to the long-duration EUV late-phase arcade---bridging thermal soft X-rays, multi-band EUV imaging, and Sun-as-star irradiance spectroscopy.

The paper is structured as follows. Section~\ref{sec:datamethods} defines the multi-vantage coordinate framework (Section~\ref{sec:reduction}), observational datasets (Section~\ref{sec:obs}), image processing and magnetic reconnection flux determination (Section~\ref{sec:sdomethods}), and plasma thermodynamic diagnostics (Section~\ref{sec:methods}). Section~\ref{sec:results} presents the observational results, covering the overall chronology (Section~\ref{subsec:overall}), GOES soft X-ray diagnostics and plasma thermodynamics (Section~\ref{subsec:goes}), Aditya-L1 SoLEXS soft X-ray observations (Section~\ref{subsec:aditya}), Solar Orbiter EUI multi-vantage imaging (Section~\ref{subsec:stix}), SDO AIA ribbon expansion and reconnection flux (Section~\ref{subsec:aia}), SDO EVE line cooling cascade (Section~\ref{subsec:eve}), SDO HMI photospheric magnetic field and Doppler velocity evolution (Section~\ref{subsec:hmi}), and GOES-18 SUVI radiometry (Section~\ref{subsec:suvi}). Section~\ref{sec:discussion} discusses the magnetic reconnection dynamics and flux budget (Section~\ref{subsec:disc_flux}), chromospheric evaporation and thermal energy balance (Section~\ref{subsec:disc_thermo}), and cooling mechanisms and multi-thermal arcade evolution (Section~\ref{subsec:disc_cooling}). Section~\ref{sec:conclusion} summarizes the principal conclusions.

\section{Data and Methodology}\label{sec:datamethods}

\subsection{Multi-vantage geometry and coordinate framework}\label{sec:reduction}
The 2026 February 1 X8.1 flare originated in NOAA Active Region 14366, centered at heliographic coordinates N13.8, E34.7. In helioprojective Cartesian coordinates viewed from Earth, the active region centroid is located at $(T_x, T_y) = (-540.0^{\prime\prime}, +315.0^{\prime\prime})$. From the Earth vantage (SDO, GOES-18, and Aditya-L1), the heliocentric viewing angle is $\theta = 39.77^\circ$, corresponding to an observing direction cosine of $\mu = \cos\theta = 0.7686$. Because the flaring active region is situated well away from disk center in the northeast quadrant, projection foreshortening is significant: planar surface features are foreshortened by $1/\mu_0 = 1.301$ ($+30.1$\%) at the region centroid, while line-of-sight magnetic fluxes deprojected under a local radial-field assumption ($B_r = B_{\mathrm{LOS}}/\mu$) scale by $1/\mu_0^2 = 1.693$ ($+69.3$\%).

To ensure spatial consistency across all instruments and eliminate projection distortions, a standardized coordinate system is established, centered at $(T_x, T_y) = (-540.0^{\prime\prime}, +315.0^{\prime\prime})$ directly in each instrument's helioprojective Cartesian frame. The active region center was verified empirically from the multi-wavelength flare evolution:
\begin{itemize}
\item SDO/AIA 1600~{\AA} ribbon centroid: $(-535.2^{\prime\prime}, +317.1^{\prime\prime})$;
\item SDO/AIA 131~{\AA} loop arcade centroid: $(-546.4^{\prime\prime}, +318.0^{\prime\prime})$;
\item SDO/HMI line-of-sight magnetic bipole centroid ($|B| > 300$~G): $(-539.6^{\prime\prime}, +317.6^{\prime\prime})$;
\item Early impulsive footpoint brightening (23:52:14~UT): $(-529.4^{\prime\prime}, +319.7^{\prime\prime})$.
\end{itemize}
Based on these centroids, image analysis employs two standardized fields of view (FOV):
\begin{enumerate}
\item A primary Active Region FOV of $450^{\prime\prime}\times450^{\prime\prime}$ spanning Solar-X $[-765.0^{\prime\prime}, -315.0^{\prime\prime}]$ and Solar-Y $[+90.0^{\prime\prime}, +540.0^{\prime\prime}]$. At the plate scales of AIA ($0.6^{\prime\prime}$/pixel) and HMI ($0.5^{\prime\prime}$/pixel), this corresponds to exact integer grids of $750\times750$ pixels and $900\times900$ pixels, respectively. This FOV fully encloses both sunspot polarities, the core Polarity Inversion Line (PIL), conjugate flare ribbons, and the high-altitude post-flare loop arcade without boundary clipping.
\item A wide overview FOV of $600^{\prime\prime}\times600^{\prime\prime}$ ($[-840.0^{\prime\prime}, -240.0^{\prime\prime}]\times[+15.0^{\prime\prime}, +615.0^{\prime\prime}]$; $1000\times1000$ AIA pixels, $1200\times1200$ HMI pixels) providing surrounding magnetic network and quiet-Sun baseline context.
\end{enumerate}

Coordinated spaceborne observatories recorded the flare from distinct heliocentric locations. Solar Orbiter was positioned at a heliocentric distance of $0.6098$~AU and a heliographic longitude of $+13.37^\circ$~W ($\theta_{\mathrm{SO}} = 52.31^\circ$, $\mu_{\mathrm{SO}} = 0.6113$), receiving $2.61\times$ higher solar photon flux and observing EUV loops from an oblique western angle with a light-travel advance of $\Delta t = -187.35$~s relative to Earth. Aditya-L1 was located at the Sun-Earth Lagrangian L1 point, with a geocentric light-travel advance of $+4.59$~s. All times quoted in this paper are converted to Earth-geocenter arrival time (UT) unless explicitly noted otherwise.

\subsection{Observational datasets}\label{sec:obs}
Table~\ref{tab:obslog} summarizes the observational datasets utilized in this study. GOES-18/EXIS XRS provides calibrated 1-s Level-2 science irradiances in the 0.5--4~{\AA} (XRS-A) and 1--8~{\AA} (XRS-B) bands \cite{chamberlin2009,hanser1996}. GOES-18/SUVI records full-disk EUV imagery across six channels (94, 131, 171, 195, 284, 304~{\AA}) and generates automated flare location (flloc) products at 4-minute cadence \cite{seaton2018}.

SDO provides continuous solar coverage: AIA records full-disk images in seven EUV passbands (94, 131, 171, 193, 211, 304, 335~{\AA}) at 12-s cadence and two UV/continuum bands (1600, 1700~{\AA}) at 24-s cadence \cite{lemen2012}; HMI provides line-of-sight magnetograms, continuum intensity, and Dopplergrams at 45-s cadence \cite{scherrer2012}; and EVE provides Level-2B line irradiances across 6--105~nm from MEGS-A/B at 10-s cadence \cite{woods2012}.

Dual-band EUV imaging from Solar Orbiter/EUI Full Sun Imager (FSI) supplies calibrated 17.4~nm and 30.4~nm contexts at an angular scale of $4.44^{\prime\prime}$/pixel ($1.96$~Mm/pixel at $0.61$~AU) \cite{rochus2020}. Concurrent hard X-ray count profiles across 4--150~keV from Solar Orbiter/STIX provide independent timing of non-thermal electron signatures \cite{krucker2020}. Soft X-ray spectral evolution from the L1 vantage is recorded by the Solar Low Energy X-ray Spectrometer (SoLEXS) on Aditya-L1, yielding 1-s count rates and 340-channel spectra in the 1--22~keV band using Silicon Drift Detectors \cite{sankara2017}.

Pre-flare background levels are determined from quiet intervals preceding flare onset: 23:20--23:35~UT for GOES-18 XRS, 22:00--23:30~UT for SDO AIA and HMI, and 23:00--23:30~UT for SDO EVE.

\begin{table}[htbp]
\caption{Observation log for the 2026 February 1 X8.1 flare (thermal, EUV, and magnetic datasets).}\label{tab:obslog}%
{\footnotesize\setlength{\tabcolsep}{3pt}\begin{tabular}{@{}>{\raggedright\arraybackslash}p{2.7cm}>{\raggedright\arraybackslash}p{3.1cm}>{\raggedright\arraybackslash}p{3.0cm}>{\raggedright\arraybackslash}p{3.4cm}@{}}
\toprule
Mission / Instrument & Data Product & Observation Window (UT) & Passband / Energy \\
\midrule
GOES-18 XRS & Level-2 1-s irradiance & Feb 1 23:20--Feb 2 01:15 & 0.5--4~{\AA}, 1--8~{\AA} \\
GOES-18 SUVI & Level-2 images \& flloc & Feb 1 23:28--Feb 2 00:30 & 94, 131, 171, 195, 284, 304~{\AA} \\
SDO AIA & Level-1 calibrated images & Feb 1 22:00--Feb 2 02:00 & 94--335~{\AA}, 1600~{\AA}, 1700~{\AA} \\
SDO HMI & Level-1 LOS \& Doppler & Feb 1 22:00--Feb 2 02:00 & Fe\,{\sc i} 6173~{\AA} \\
SDO EVE & Level-2B line irradiances & Feb 1 23:00--Feb 2 02:00 & 6--105~nm (MEGS-A/B) \\
Solar Orbiter EUI & Level-2 FSI images & Feb 1 23:50, Feb 2 00:00 & 17.4~nm, 30.4~nm \\
Solar Orbiter STIX & Level-1 science rates & Feb 1 23:45--Feb 2 00:15 & 4--150~keV (context) \\
Aditya-L1 SoLEXS & Level-1 rates \& SDD2 spectra & Feb 1 23:00--Feb 2 00:30 & 1--22~keV \\
\botrule
\end{tabular}}
\end{table}

\subsection{Image processing, ribbon segmentation, and magnetic flux determination}\label{sec:sdomethods}
SDO/AIA Level-1 data are calibrated using standard SolarSoft and SunPy reduction pipelines, correcting for dark current, flat-fielding, and exposure normalization to units of data numbers per second ($\mathrm{DN\,s^{-1}}$). During the flare peak, core EUV pixels saturate the AIA CCD detectors (raw counts $>16000$~DN), causing vertical charge bleeding along CCD columns (affecting $3.4$\% of cutout pixels in 193~{\AA}, $1.4$\% in 131~{\AA}, and $0.9$\% in 171~{\AA}). Saturated pixels and their associated column-bleed artifacts are identified, contoured, and excluded from segmentation and difference-image scaling, ensuring that derived ribbon masks and threshold metrics remain robust.

Chromospheric flare ribbons are identified using base-difference images in the AIA 1600~{\AA} and 1700~{\AA} channels, with the pre-flare reference taken at 23:30~UT. A ribbon pixel is defined when the base-difference intensity exceeds a $5\sigma$ threshold above the pre-flare background fluctuation (Equation~(\ref{eq:ribbon_thresh})):
\begin{equation}\label{eq:ribbon_thresh}
I_{\mathrm{diff}}(x, y, t) = I(x, y, t) - I(x, y, t_{\mathrm{pre}}) > 5\,\sigma_{\mathrm{bg}},
\end{equation}
where $\sigma_{\mathrm{bg}}$ is evaluated from a quiescent plage-free quiet-Sun subregion within the active region field of view. To prevent double-counting previously energized magnetic flux, newly brightened ribbon pixels are dynamically tracked. Let $\mathcal{M}_{\mathrm{ribbon}}(t)$ denote the spatial set of all pixels satisfying the brightening condition (\ref{eq:ribbon_thresh}) at time $t$. The newly brightened ribbon mask at time $t$ is computed as:
\begin{equation}\label{eq:new_ribbon}
\Delta\mathcal{M}(t) = \mathcal{M}_{\mathrm{ribbon}}(t) \setminus \bigcup_{\tau < t} \mathcal{M}_{\mathrm{ribbon}}(\tau),
\end{equation}
where $\setminus$ represents the set difference operator. The cumulative swept ribbon area $A_{\mathrm{cum}}(t)$ is the cumulative union of newly brightened pixels:
\begin{equation}\label{eq:acum}
A_{\mathrm{cum}}(t) = \sum_{\tau \le t} \Delta A(\tau) = \bigcup_{\tau \le t} \Delta\mathcal{M}(\tau),
\end{equation}
which increases monotonically throughout the flare, whereas the instantaneous bright ribbon area $A_{\mathrm{inst}}(t) = |\mathcal{M}_{\mathrm{ribbon}}(t)|$ rises to a peak during maximum energy deposition and subsequently decreases as early-brightened footpoints cool below the detection threshold. To evaluate the sensitivity of the segmentation algorithm to the choice of intensity threshold, the analysis was systematically repeated across thresholds of $3\sigma$, $5\sigma$ (fiducial), and $7\sigma$. While a lower $3\sigma$ cut captures more diffuse ribbon edges and pre-existing plage (increasing baseline gross area by $+14.2$\%), the net cumulative reconnected flux varies by only $\pm8.4$\% around the fiducial value ($1.47\times10^{21}$~Mx at $7\sigma$ to $1.73\times10^{21}$~Mx at $3\sigma$), demonstrating that the core reconnection flux is dominated by high-intensity ribbon kernels rooted in strong magnetic fields. The projected ribbon area is calculated as $A_{\mathrm{proj}}(t) = N_{\mathrm{pix}}(t) \times (0.6^{\prime\prime}\times725\,\mathrm{km})^2$. To account for spatial foreshortening, heliocentric angles $\theta(x, y)$ and direction cosines $\mu(x, y) = \cos\theta(x, y)$ are computed for every pixel on the active region grid. The true deprojected chromospheric ribbon area is obtained by pixel-by-pixel integration:
\begin{equation}\label{eq:atrue}
A_{\mathrm{true}}(t) = \sum_{i \in \mathrm{ribbon}} \frac{dA_{\mathrm{proj}}}{\mu(x_i, y_i)}.
\end{equation}
Because the flaring ribbons extend over a substantial spatial range toward the limb, the effective pixel-integrated deprojection factor is $\langle 1/\mu \rangle = A_{\mathrm{true}}/A_{\mathrm{proj}} = 1.342$, slightly higher than the point-like active region center factor ($1/\mu_0 = 1.301$).

The cumulative magnetic reconnection flux $\Phi_{\mathrm{rec}}(t)$ is determined by integrating the photospheric magnetic flux swept by the newly brightened ribbon area \cite{forbes1984,qiu2007,miklenic2007,kazachenko2017}. In standard magnetic reconnection theory, because newly reconnected field lines connect conjugate footpoints across the Polarity Inversion Line, each reconnected flux tube maps to both positive and negative ribbon footpoints. Consequently, the physical reconnection flux is defined per polarity as:
\begin{equation}\label{eq:phirec}
\Phi_{\mathrm{rec}}(t) = \frac{1}{2}\int_{A_{\mathrm{ribbon}}(t)} |B(\mathbf{x})|\,dA = \frac{1}{2}\left[\Phi^+(t) + \Phi^-(t)\right],
\end{equation}
whereas the total two-polarity unsigned flux sum across both ribbons is $\Phi_{\mathrm{tot}}(t) = \Phi^+(t) + \Phi^-(t) = 2\,\Phi_{\mathrm{rec}}(t)$. This integral is evaluated using two complementary magnetic field treatments from co-registered SDO/HMI line-of-sight magnetograms resampled to the AIA grid:
\begin{enumerate}
\item \textit{Line-of-Sight (LOS) Ribbon Flux:} $\Phi_{\mathrm{rec, LOS}}(t) = \frac{1}{2}\sum_{i} |B_{\mathrm{LOS}}(x_i, y_i)|\,dA_{\mathrm{proj}}$, which provides a direct observational lower bound.
\item \textit{Radial Deprojected Reconnection Flux:} $\Phi_{\mathrm{rec, rad}}(t) = \frac{1}{2}\sum_{i} \frac{|B_{\mathrm{LOS}}(x_i, y_i)|}{\mu(x_i, y_i)^2}\,dA_{\mathrm{proj}} = \frac{1}{2}\sum_{i} |B_r(x_i, y_i)|\,dA_{\mathrm{true}}$ under the standard local radial-field assumption ($B_r = B_{\mathrm{LOS}}/\mu$).
\end{enumerate}
It is noted that while the radial-field assumption ($B_r = B_{\mathrm{LOS}}/\mu$) is widely adopted in empirical ribbon flux studies \cite{forbes1984,qiu2007,miklenic2007,kazachenko2017}, near highly sheared Polarity Inversion Lines where horizontal field components dominate ($B_{\mathrm{horiz}} \gg B_{\mathrm{LOS}}$), $B_{\mathrm{LOS}}/\mu$ serves as an approximation of the normal component. By reporting both the direct line-of-sight flux ($\Phi_{\mathrm{rec, LOS}}$) and the radial deprojected flux ($\Phi_{\mathrm{rec, rad}}$), robust observational lower and upper bounds on the true physical reconnection flux are established.
The instantaneous reconnection rate is computed as the numerical time derivative:
\begin{equation}\label{eq:phidot}
\dot{\Phi}_{\mathrm{rec}}(t) = \frac{d\Phi_{\mathrm{rec}}(t)}{dt}.
\end{equation}

Active region magnetic evolution is tracked across HMI magnetograms using threshold cuts of $|B| > 20, 50, 100$~G. Magnetic imbalance is evaluated as $(\Phi^+ - \Phi^-)/(\Phi^+ + \Phi^-)$. The core Polarity Inversion Line is extracted where $|\nabla B| > 50$~G/pixel and $|B| < 500$~G, and the PIL-associated flux is computed following Schrijver's parameter $R$ \cite{schrijver2007}:
\begin{equation}\label{eq:schrijver_r}
R = \sum_{\mathrm{PIL}} |B_{\mathrm{LOS}}|\,dA.
\end{equation}
HMI Dopplergrams are calibrated by subtracting the SDO spacecraft orbital velocity vector and the differential solar rotation profile, isolating localized photospheric line-of-sight velocity perturbations.

\subsection{Plasma thermodynamic diagnostics and EUV radiometry}\label{sec:methods}
Soft X-ray plasma parameters are derived from the GOES-18 0.5--4~{\AA} ($F_A$) and 1--8~{\AA} ($F_B$) flux ratio using the updated CHIANTI-based temperature and emission measure calibrations of \cite{white2005}. The method assumes an isothermal emitting plasma, yielding temperature $T_e(t)$ and volume emission measure $EM(t) = \int n_e^2\,dV$. The smoothed time derivative $dF_B/dt$ is calculated via Savitzky-Golay filtering and serves as an empirical proxy for the non-thermal electron beam heating rate under the Neupert effect hypothesis \cite{neupert1968,veronig2002,veronig2005}.

The radiant energy emitted in the soft X-ray domain is computed by integrating the 1--8~{\AA} irradiance profile across the event window:
\begin{equation}\label{eq:esxr}
E_{\mathrm{SXR}} = 4\pi\,d_{\mathrm{Earth}}^2 \int F_B(t)\,dt = 4\pi\,d_{\mathrm{Earth}}^2\,\mathcal{F}_{\mathrm{SXR}},
\end{equation}
in which $\mathcal{F}_{\mathrm{SXR}}$ represents the time-integrated soft X-ray fluence received at Earth distance ($d_{\mathrm{Earth}} = 1.0$~AU).

The peak thermal energy of the flaring plasma is estimated from the GOES emission measure and temperature:
\begin{equation}\label{eq:eth}
E_{\mathrm{th}} = 3\,n_e\,k_B\,T_e\,V = 3\,k_B\,T_e\,\sqrt{EM \cdot V},
\end{equation}
where $n_e = \sqrt{EM/V}$ is the average electron number density and $V$ is the emitting plasma volume. Rather than assuming an isotropic cube or sphere, the post-flare emitting volume is modeled as a semicircular cylindrical loop arcade bridging the conjugate flare ribbons \cite{emslie2012,aschwanden2015}. For an arcade of span (ribbon separation) $d \approx 35$~Mm, length $L_{\mathrm{arcade}} \approx 80$~Mm, and loop cross-sectional radius $r \approx d/2$, the enclosed arcade envelope volume is:
\begin{equation}\label{eq:varcade}
V_{\mathrm{arcade}} = \frac{\pi}{8}\,d^2\,L_{\mathrm{arcade}} = C_{\mathrm{geom}}\,A_{\mathrm{true}}^{3/2},
\end{equation}
where $C_{\mathrm{geom}} \approx \frac{\pi}{8} d^2 L_{\mathrm{arcade}} / A_{\mathrm{true}}^{3/2} \approx 0.032$ represents the dimensionless geometrical shape factor reconciling the ribbon footprint with the semicircular coronal arcade. This yields an arcade envelope volume of $V_{\mathrm{arcade}} \approx 3.85\times10^{28}$~cm$^3$. Accounting for multi-strand loop filling, the actual emitting plasma volume is $V = f\,V_{\mathrm{arcade}}$, where $f$ denotes the volumetric filling factor. Across the standard physical range $f = 0.05$--$0.20$ \cite{emslie2012}, the plasma volume spans $V \approx (1.93\text{--}7.70)\times10^{27}$~cm$^3$, and the peak thermal energy $E_{\mathrm{th}}$ is evaluated accordingly.

SDO/EVE Level-2B line irradiances from MEGS-A/B are analyzed to trace the multi-thermal cooling cascade. Each emission line profile is fitted with a Gaussian model plus a linear background:
\begin{equation}\label{eq:gauss_eve}
F(\lambda) = A\,\exp\left[-\frac{(\lambda - \lambda_0)^2}{2\,\sigma^2}\right] + B_0 + B_1\,\lambda,
\end{equation}
yielding line-integrated irradiance, centroid wavelength shift $\Delta\lambda = \lambda_0 - \lambda_{\mathrm{rest}}$, and line-of-sight Doppler velocity $v = c\,(\Delta\lambda/\lambda_{\mathrm{rest}})$. EVE Doppler measurements are evaluated against an instrumental systematic calibration floor of $0.02$~nm \cite{woods2012}. The full EUV radiant energy excess across the 6--105~nm passband is integrated from background-subtracted EVE spectra.

\section{Results and Analysis}\label{sec:results}

\subsection{Flare chronology and multi-thermal overview}\label{subsec:overall}
\begin{figure}[!htbp]
\centering
\includegraphics[width=0.92\textwidth,height=0.55\textheight,keepaspectratio]{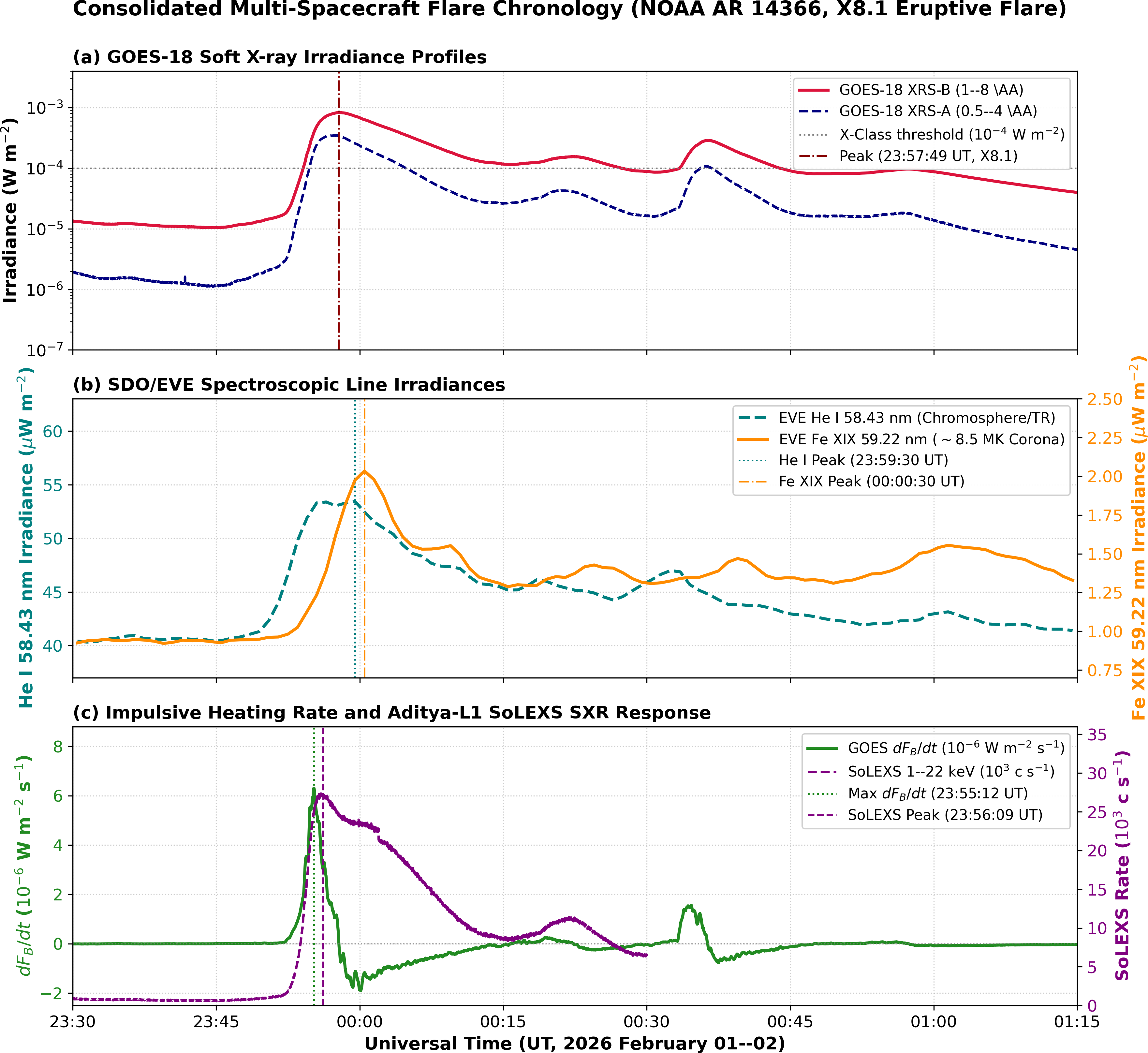}
\caption{Consolidated Earth-aligned timeline of the 2026 February 1 X8.1 flare in NOAA AR~14366. (a) GOES-18 soft X-ray fluxes (XRS-B 1--8~{\AA} red solid line, XRS-A 0.5--4~{\AA} blue dashed line, $\mathrm{W\,m^{-2}}$) with the X-class threshold ($10^{-4}\ \mathrm{W\,m^{-2}}$) and annotated flare peak at 23:57:49~UT (GOES X8.1). (b) SDO/EVE spectral line irradiances showing chromospheric/TR He\,{\sc i} 58.43~nm (teal dashed line, left axis) and hot flare coronal Fe\,{\sc xix} 59.22~nm ($\sim 8.5$~MK, orange solid line, right axis). (c) GOES-18 soft X-ray derivative $dF_B/dt$ (forest green solid line, left axis; peaking at 23:55:12~UT) tracking energy deposition rate, plotted alongside Aditya-L1 SoLEXS 1--22~keV count rate (purple dashed line, right axis; peaking at 23:56:09~UT).}\label{fig:timeline}
\end{figure}

The 2026 February 1 X8.1 flare displays a coherent eruptive sequence linking magnetic reconnection, chromospheric heating, loop filling, and multi-thermal cooling. Figure~\ref{fig:timeline} displays the consolidated Earth-aligned timeline, aligning soft X-ray, EUV irradiance, soft X-ray heating derivative $dF_B/dt$, and Aditya-L1 SoLEXS high-energy count rates. Table~\ref{tab:timing} details the precise timing sequence of peak responses.

The flare onset begins at 23:44:00~UT with a gradual rise in GOES soft X-rays. Impulsive chromospheric heating begins at 23:50:00~UT as AIA 1600~{\AA} ribbons brighten and expand away from the core PIL. The GOES soft X-ray derivative $dF_B/dt$ peaks at 23:55:12~UT, marking the maximum rate of energy release. Within $\pm20$~s of this derivative maximum, the AIA 1600~{\AA} ribbon intensity peaks (23:55:02~UT), transition-region O\,{\sc iv} 55.44~nm emission peaks (23:55:30~UT), and the GOES isothermal plasma temperature reaches its maximum of $T_e = 23.19$~MK (23:55:32~UT).

Aditya-L1 SoLEXS 1--22~keV soft X-ray emission reaches its peak net count rate at 23:56:09~UT, leading the GOES 1--8~{\AA} flux maximum by 101~s (Section~\ref{subsec:aditya}). GOES-18/SUVI full-disk EUV emissions peak across all six channels in the 23:56~UT observation slot (Section~\ref{subsec:suvi}). The GOES XRS-B flux culminates at 23:57:49~UT at a peak level of $8.31\times10^{-4}$~W\,m$^{-2}$ (class X8.1 on the standard 1-minute scale; X8.31 at 1-s cadence). Maximum emission measure is attained at 23:58:16~UT ($2.515\times10^{50}$~cm$^{-3}$), exactly 164~s after peak temperature, confirming the chromospheric evaporation accumulation sequence.

Following peak emission measure, the arcade cools progressively through the EUV spectrum: hot loop channels (SDO/AIA 131 and 193~{\AA}) peak at 23:59:04--23:59:06~UT (Section~\ref{subsec:aia}), followed by EVE He\,{\sc i} and Mg\,{\sc x} at 23:59:30~UT, coronal Al\,{\sc xi} and Fe\,{\sc xix} at 00:00:30~UT, and Fe\,{\sc xvi} at 00:01:30~UT (Section~\ref{subsec:eve}). A distinct EUV late-phase arcade is detected in AIA 211~{\AA} at 01:41~UT, over 1.7~hours after flare peak (Section~\ref{subsec:disc_cooling}).

\begin{table}[htbp]
\caption{Chronology of peak responses in the 2026 February 1 X8.1 flare (Earth-geocenter UT).}\label{tab:timing}%
{\footnotesize\setlength{\tabcolsep}{3pt}\begin{tabular}{@{}>{\raggedright\arraybackslash}p{3.0cm}>{\raggedright\arraybackslash}p{1.7cm}>{\raggedright\arraybackslash}p{3.2cm}>{\raggedright\arraybackslash}p{4.3cm}@{}}
\toprule
Diagnostic / Channel & Peak Time (UT) & Peak Value & Physical Identification \\
\midrule
GOES SXR onset & 23:44:00 & $6.55\times10^{-6}$~W\,m$^{-2}$ & Flare initiation \\
AIA 1600~{\AA} ribbon onset & 23:50:00 & $5544$~arcsec$^2$ (proj.) & Initial ribbon expansion \\
AIA 1600~{\AA} ribbon flux & 23:55:02 & Net excess $\times2.3$ & Impulsive footpoint heating \\
GOES $dF_B/dt$ maximum & 23:55:12 & $6.30\times10^{-6}$~W\,m$^{-2}$\,s$^{-1}$ & Peak energy deposition rate \\
EVE O\,{\sc iv} 55.44~nm & 23:55:30 & $+32$\% excess & Transition region heating \\
GOES isothermal $T_e$ & 23:55:32 & $23.19$~MK & Maximum plasma temperature \\
SUVI 6-band flux \& area & 23:56:00 & $10{,}211$~arcsec$^2$ & Peak EUV recruitment ($12.5''^2\,\mathrm{s}^{-1}$) \\
SoLEXS 1--22~keV & 23:56:09 & $2.73\times10^{4}$~c\,s$^{-1}$ net & Soft X-ray peak ($-101$~s vs GOES) \\
GOES XRS-B 1--8~{\AA} & 23:57:49 & $8.31\times10^{-4}$~W\,m$^{-2}$ & Flare maximum (GOES class X8.1) \\
GOES emission measure & 23:58:16 & $2.515\times10^{50}$~cm$^{-3}$ & Peak evaporated plasma mass \\
AIA Fe\,{\sc xxi} 131~{\AA} & 23:59:04 & Saturated core & Hot arcade core ($T \sim 10$~MK) \\
AIA Fe\,{\sc xxiv} 193~{\AA} & 23:59:06 & Saturated core & Super-hot arcade core ($T \sim 20$~MK) \\
EVE He\,{\sc i} 58.43~nm & 23:59:30 & $+33$\% excess & Chromospheric recombination \\
EVE Mg\,{\sc x} 60.98~nm & 23:59:30 & $+9$\% excess & Warm coronal response ($T \sim 1.0$~MK) \\
EVE Al\,{\sc xi} 56.81~nm & 00:00:30 & $+70$\% excess & Hot coronal cooling ($T \sim 1.6$~MK) \\
EVE Fe\,{\sc xix} 59.22~nm & 00:00:30 & $+127$\% excess & Flare-hot coronal cooling ($T \sim 8.9$~MK) \\
EVE Fe\,{\sc xvi} 33.54~nm & 00:01:30 & $+22$\% excess & Warm coronal cooling ($T \sim 2.5$~MK) \\
GOES SXR half-power & 00:03:35 & $4.16\times10^{-4}$~W\,m$^{-2}$ & Conductive/radiative decay ($+5.8$~min) \\
AIA Fe\,{\sc xiv} 211~{\AA} & 01:41:00 & Net excess & EUV late-phase arcade \\
\botrule
\end{tabular}}
\end{table}

\subsection{GOES soft X-ray diagnostics and plasma thermodynamics}\label{subsec:goes}
\begin{figure}[!htbp]
\centering
\includegraphics[width=0.92\textwidth,height=0.55\textheight,keepaspectratio]{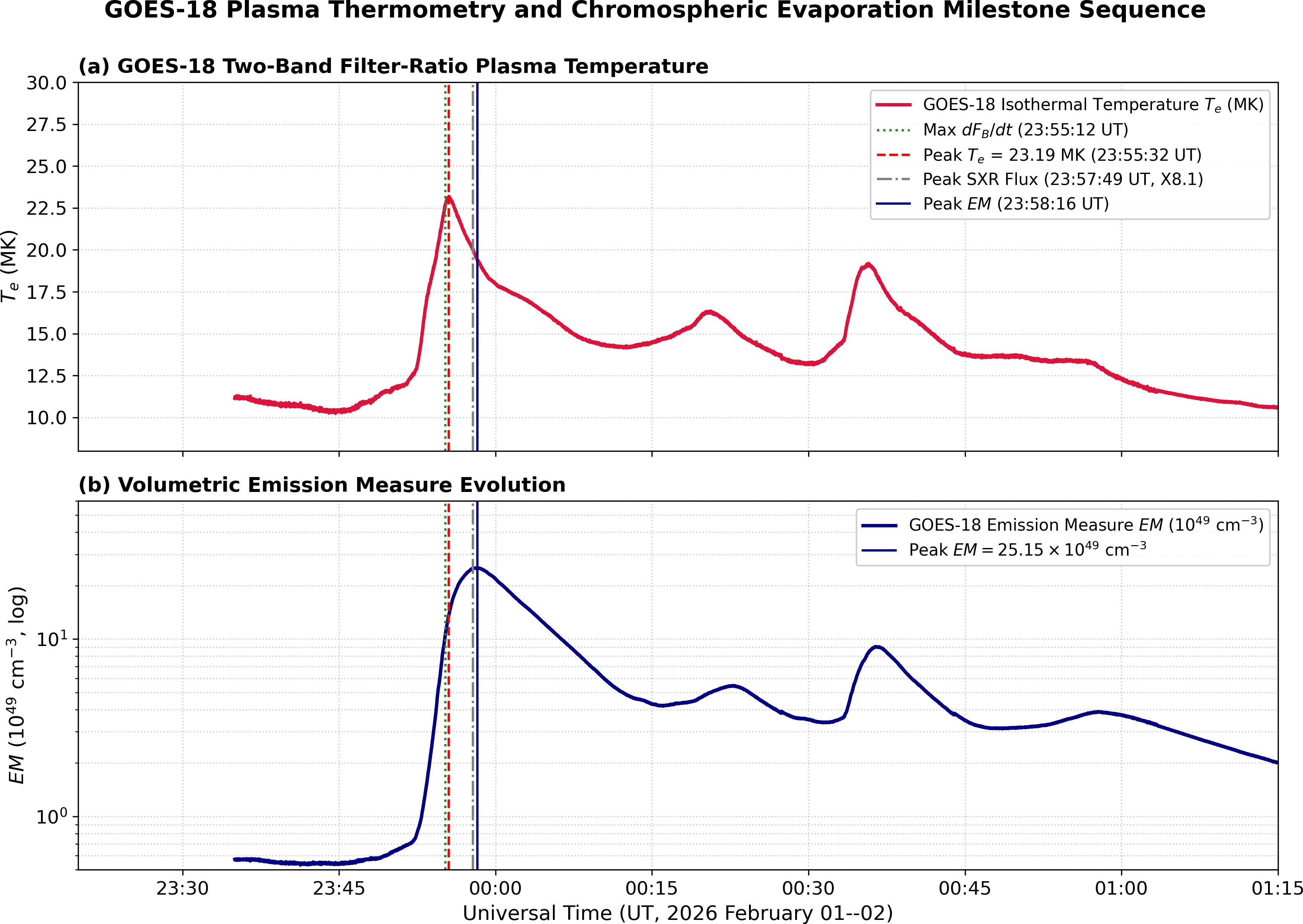}
\caption{GOES-18 plasma thermometry and thermodynamic evolution. (a) Isothermal temperature $T_e$ (MK) derived from the XRS-A/XRS-B filter ratio \cite{white2005}, peaking at $T_e = 23.19$~MK at 23:55:32~UT. (b) Volume emission measure $EM$ ($10^{49}$~cm$^{-3}$), peaking at $2.515\times10^{50}$~cm$^{-3}$ at 23:58:16~UT. Vertical lines denote four critical thermodynamic milestones: peak energy release rate $dF_B/dt$ (23:55:12~UT, green dotted), peak temperature (23:55:32~UT, red dashed), peak soft X-ray flux (23:57:49~UT, grey dashed), and peak emission measure (23:58:16~UT, navy dash-dotted), demonstrating the standard chromospheric evaporation sequence where peak heating and temperature precede the maximum accumulated emission measure.}\label{fig:teem}
\end{figure}

The GOES-18 XRS light curve establishes the overall soft X-ray temporal profile and thermal evolution for the event (Figure~\ref{fig:teem}). The 1--8~{\AA} flux rises from a pre-flare background of $6.55\times10^{-6}$~W\,m$^{-2}$ (C6.5 level) to a peak of $8.31\times10^{-4}$~W\,m$^{-2}$ at 23:57:49~UT, corresponding to an X8.31 flare on the 1-s scale and X8.1 on the standard SWPC 1-minute averaged scale. The 0.5--4~{\AA} channel peaks at $3.42\times10^{-4}$~W\,m$^{-2}$, yielding an XRS-A/XRS-B flux ratio of $0.411$ at peak. The flare exhibits an impulsive rise ($\sim 13$~minutes from onset to peak) followed by rapid early decay, reaching half-power at 00:03:35~UT ($+5.8$~minutes after peak). Applying Equation~(\ref{eq:esxr}) across the 23:20--01:15~UT interval yields an Earth-received soft X-ray fluence of $\mathcal{F}_{\mathrm{SXR}} = 0.851$~J\,m$^{-2}$, corresponding to an isotropic coronal radiant energy of $E_{\mathrm{SXR}} = 2.39\times10^{30}$~erg (or $1.03\times10^{30}$~erg with $\mathcal{F}_{\mathrm{SXR}} = 0.366$~J\,m$^{-2}$ when restricted to the 23:44--00:04~UT SWPC flare window).

The two-band filter-ratio thermometry reveals that plasma temperature peaks at $T_e = 23.19$~MK at 23:55:32~UT, exactly 20~s after the derivative maximum ($dF_B/dt$) and 137~s prior to the soft X-ray flux maximum. In contrast, the volume emission measure peaks after the flux maximum, reaching $EM = 2.515\times10^{50}$~cm$^{-3}$ at 23:58:16~UT. At peak emission measure, the isothermal temperature has cooled to $T_e \approx 19.5$~MK.

Adopting the true deprojected chromospheric ribbon area at peak ($A_{\mathrm{true}} = 7301$~Mm$^2$; Section~\ref{subsec:aia}), ribbon separation $d \approx 35$~Mm, and arcade length $L_{\mathrm{arcade}} \approx 80$~Mm, Equation~(\ref{eq:varcade}) gives an arcade envelope volume of $V_{\mathrm{arcade}} = \frac{\pi}{8} d^2 L_{\mathrm{arcade}} \approx 3.85\times10^{28}$~cm$^3$ (corresponding to $C_{\mathrm{geom}} \approx 0.032$). For a fiducial volumetric filling factor of $f = 0.10$, the emitting plasma volume is $V = f\,V_{\mathrm{arcade}} \approx 3.85\times10^{27}$~cm$^3$, yielding a mean electron number density of $n_e = \sqrt{EM/V} \approx 2.56\times10^{11}$~cm$^{-3}$ at peak emission measure ($EM = 2.515\times10^{50}$~cm$^{-3}$). Evaluated from Equation~(\ref{eq:eth}), the resulting peak thermal energy is $E_{\mathrm{th}} \approx 6.75\times10^{30}$~erg. Considering the plausible volumetric filling factor range $f = 0.05$--$0.20$ \cite{emslie2012}, the peak thermal energy is rigorously bounded within:
\begin{equation}\label{eq:eth_bound}
E_{\mathrm{th}} \approx (4.78\text{--}9.56)\times10^{30}\,\mathrm{erg}.
\end{equation}
This thermal energy is fully consistent with the non-thermal electron beam energy ($E_{\mathrm{nonth}} \sim 2.00\times10^{31}$~erg at the fiducial cutoff threshold $E_c = 25$~keV, bounded within $[1.51\text{--}2.81]\times10^{31}$~erg across $E_c = 20$--$30$~keV) determined from coordinated hard X-ray spectroscopy, confirming that thick-target beam heating provides sufficient energy to power the evaporated thermal plasma.

\subsection{Aditya-L1 SoLEXS soft X-ray observations}\label{subsec:aditya}
Stationed at the Sun-Earth Lagrangian point L1, the SoLEXS spectrometer on Aditya-L1 continuously monitored the eruption, recording high-rate (1~s) temporal profiles alongside 340-channel spectral measurements between 1 and 22~keV with its Silicon Drift Detectors \cite{sankara2017}. This offers an Earth-side soft X-ray benchmark entirely independent of the geostationary GOES platform.

\begin{figure}[!htbp]
\centering
\includegraphics[width=0.92\textwidth,height=0.62\textheight,keepaspectratio]{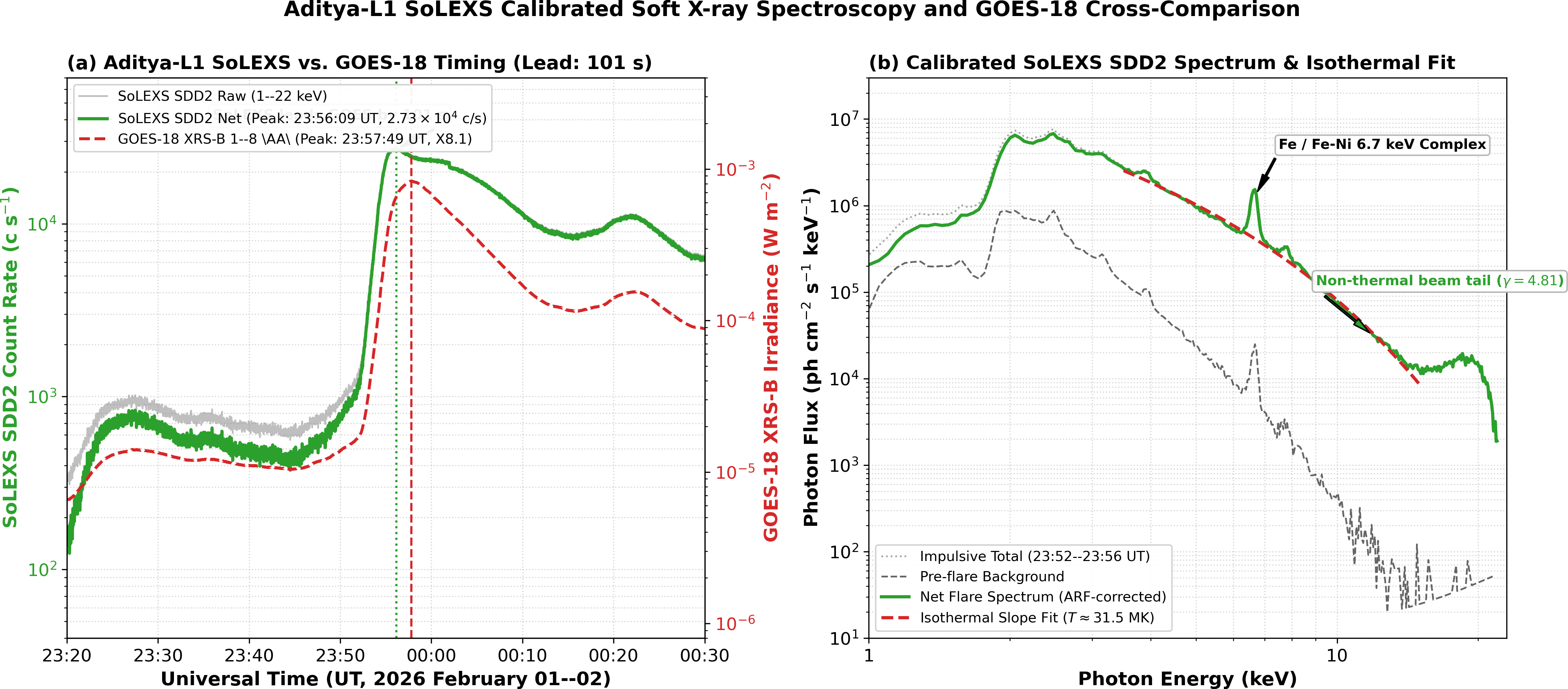}
\caption{Aditya-L1 SoLEXS soft X-ray observations. (a) High-cadence 1-s SoLEXS SDD2 (1--22~keV) net count rate (green line, left axis) compared with the GOES-18 XRS-B (1--8~{\AA}) irradiance (red dashed line, right axis), showing that the broader SoLEXS soft band peaks at 23:56:09~UT, leading GOES by 101~s. (b) Calibrated background-subtracted SoLEXS SDD2 photon flux spectrum integrated over the impulsive phase (23:52--23:56~UT) across all 340 channels (1--22~keV), displaying the 6.7~keV Fe line complex and an apparent isothermal slope fit ($T \approx 31.5$~MK), which bridges into the thick-target non-thermal beam tail at higher energies.}\label{fig:solexs}
\end{figure}

Figure~\ref{fig:solexs}a compares the SoLEXS SDD2 1--22~keV light curve with GOES-18 XRS-B. The SoLEXS count rate rises steeply from a pre-flare background of $186$~c\,s$^{-1}$ to a net peak of $27,279$~c\,s$^{-1}$ at 23:56:09~UT. The SoLEXS profile reaches its maximum 101~s before GOES-18 XRS-B (23:57:49~UT). This time lead is a physical consequence of the energy passband: SoLEXS responds to higher-energy soft X-rays (1--22~keV, including the 6.7~keV Fe line complex and high-temperature continuum), which peak earlier during the heating phase, whereas GOES 1--8~{\AA} (1.55--12.4~keV) is dominated by the accumulating cooler bulk plasma \cite{veronig2005}.

Figure~\ref{fig:solexs}b displays the calibrated SoLEXS SDD2 photon spectrum integrated over the impulsive heating phase (23:52--23:56~UT). The spectrum exhibits a prominent Fe/Fe-Ni line complex at 6.7~keV. A single-temperature thermal slope fit across 4--15~keV with the 6--8~keV Fe complex masked yields an apparent temperature of $T = 33.59\pm0.32$~MK (unmasked fit yields $31.48\pm0.51$~MK). However, an isothermal model is formally rejected across this band ($\chi^2/\mathrm{dof} = 29617/115$). Specifically, emission across 8--15~keV receives significant contributions from thick-target electron bremsstrahlung governed by a power law of index $\gamma = 4.81\pm0.04$, consistent with the high-energy non-thermal distribution detected up to 150~keV by HEL1OS CZT2 ($\gamma_{\mathrm{counts}} = 4.63\pm0.05$). Consequently, the steep apparent $\sim 31$--$34$~MK slope is not a pure single-temperature plasma, but rather reflects the thermal emission blended with an intense non-thermal electron beam tail extending to energies as low as $\sim 8$~keV. In this context, SoLEXS serves as an observational bridge connecting the dense thermal core to the particle acceleration regime.

\subsection{Solar Orbiter EUI multi-vantage observations}\label{subsec:stix}
\begin{figure}[!htbp]
\centering
\includegraphics[width=0.95\textwidth,height=0.74\textheight,keepaspectratio]{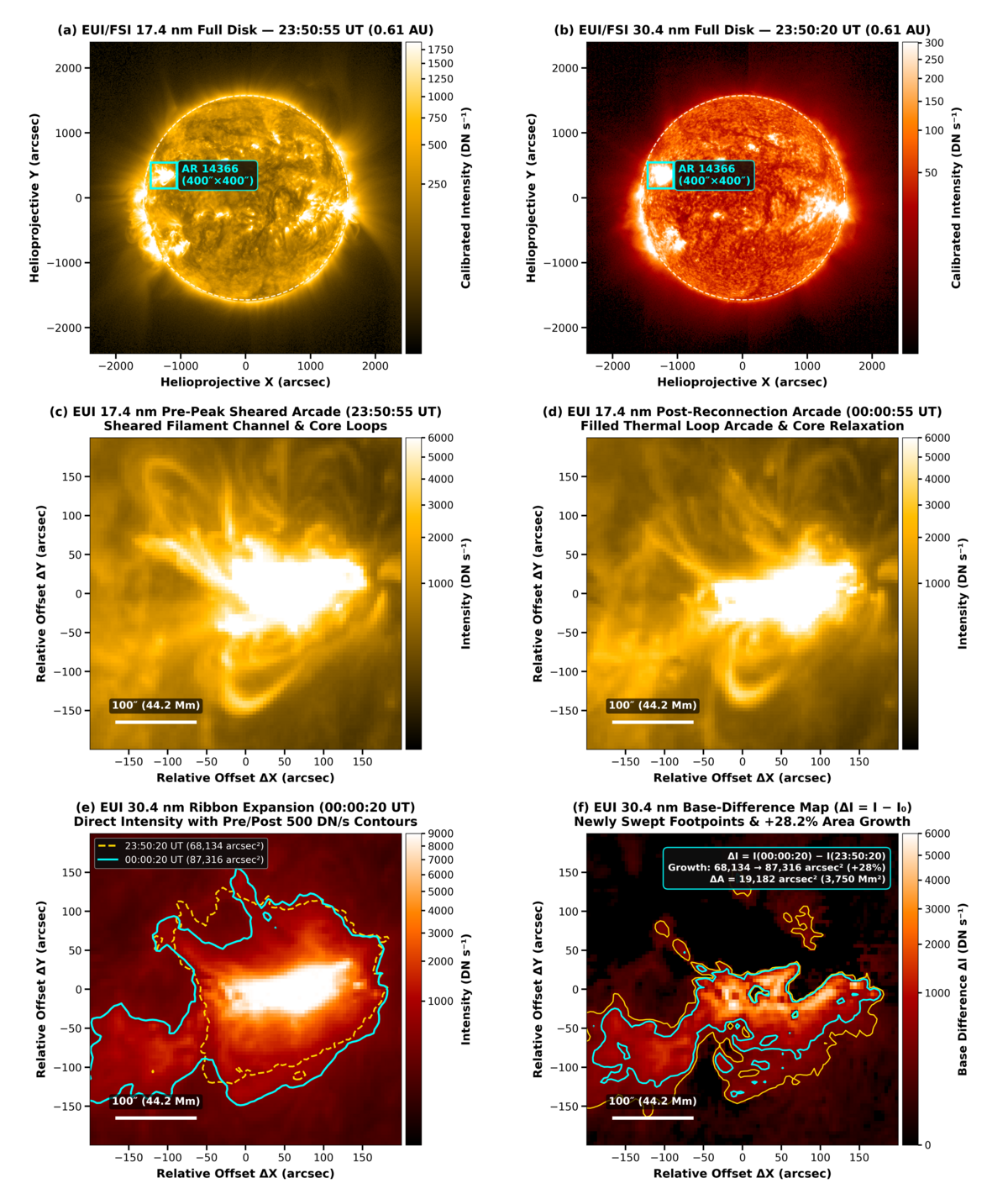}
\caption[Solar Orbiter EUI multi-vantage observations of NOAA AR~14366 from $0.61$~AU]{Solar Orbiter EUI multi-vantage observations of NOAA AR~14366 from $0.61$~AU ($\theta_{\mathrm{SO}} = 52.3^\circ$). Top row: Calibrated EUI FSI full-disk perspectives in (a) 17.4~nm (Fe\,{\sc ix/x}) at 23:50:55~UT and (b) 30.4~nm (He\,{\sc ii}) at 23:50:20~UT, with cyan boxes denoting the active region FOV. Middle row: Zoomed active region cutouts ($400''\times400''$ FOV) centered on the flaring core in FSI 17.4~nm comparing (c) pre-peak sheared filament arcade at 23:50:55~UT with (d) post-reconnection thermal flare arcade at 00:00:55~UT. Bottom row: Chromospheric flare ribbons in FSI 30.4~nm: (e) direct ribbon intensity at 00:00:20~UT with overlaid $500$~DN\,s$^{-1}$ segmentation contours (23:50:20~UT gold dashed vs 00:00:20~UT cyan solid), and (f) calibrated base-difference map ($\Delta I = I - I_0$) highlighting newly swept ribbon footpoints and +28.2\% area expansion ($68{,}134 \to 87{,}316$~arcsec$^2$). White scale bars indicate $100''$ ($44.2$~Mm). An accompanying animation showing the ribbon growth in base difference is provided as Supplementary Movie~1.}\label{fig:eui}
\end{figure}

Solar Orbiter observed the eruption from a vantage point of $0.6098$~AU and $+13.37^\circ$~W heliographic longitude ($\theta_{\mathrm{SO}} = 52.31^\circ$, $\mu_{\mathrm{SO}} = 0.6113$), viewing the active region from the west with an Earth light-travel advance of $\Delta t = -187.35$~s \cite{mueller2020}. Coordinated imaging from the Extreme Ultraviolet Imager (EUI) Full Sun Imager (FSI) captures the spatial evolution of chromospheric ribbons and the coronal arcade from this distinct geometry (Figure~\ref{fig:eui}).

In EUI 30.4~nm (He\,{\sc ii}) observations (Figure~\ref{fig:eui}e,f), conjugate flare ribbons grow from $68,134$ to $87,316$~arcsec$^2$ (+28\%) between 23:50:20~UT and 00:00:20~UT (spacecraft time; corresponding to 23:53:27 and 00:03:27~UT at Earth). In direct intensity (Figure~\ref{fig:eui}e), the expanding ribbon boundary is delineated by the $500$~DN\,s$^{-1}$ segmentation contours (gold dashed for 23:50:20~UT, cyan solid for 00:00:20~UT). The corresponding calibrated base-difference map ($\Delta I = I_{\mathrm{post}} - I_{\mathrm{pre}}$, Figure~\ref{fig:eui}f) isolates the newly swept chromospheric area ($\Delta A = 19,182$~arcsec$^2$, equivalent to $3750$~Mm$^2$ projected on the disk at 0.61~AU). An accompanying animation in base difference illustrates the continuous ribbon growth throughout this interval (Supplementary Movie~1). Simultaneously, the EUI 17.4~nm (Fe\,{\sc ix/x}) channel reveals the overlying magnetic arcade stabilizing into a dense, closed loop system bridging the conjugate ribbons (Figure~\ref{fig:eui}d).

The apparent ribbon area measured in EUI 30.4~nm ($17,067$~Mm$^2$) is a factor of $2.34\times$ larger than the deprojected AIA 1600~{\AA} ribbon area ($7301$~Mm$^2$; Section~\ref{subsec:aia}). This difference is primarily an instrumental and passband effect: EUI/FSI has a coarser plate scale of $4.44^{\prime\prime}$/pixel ($1.96$~Mm/pixel at $0.61$~AU), compared to AIA's $0.6^{\prime\prime}$/pixel ($0.435$~Mm/pixel). The larger pixel footprint ($\approx 3.84$~Mm$^2$ per EUI pixel vs $0.189$~Mm$^2$ per AIA pixel) combined with point-spread function (PSF) wing broadening and diffuse transition-region He\,{\sc ii} emission naturally captures extended halo emission surrounding the ribbons. Nonetheless, the relative growth rate (+28\% through flare maximum) confirms continued reconnection recruitment.

\begin{figure}[!htbp]
\centering
\includegraphics[width=0.98\textwidth,height=0.48\textheight,keepaspectratio]{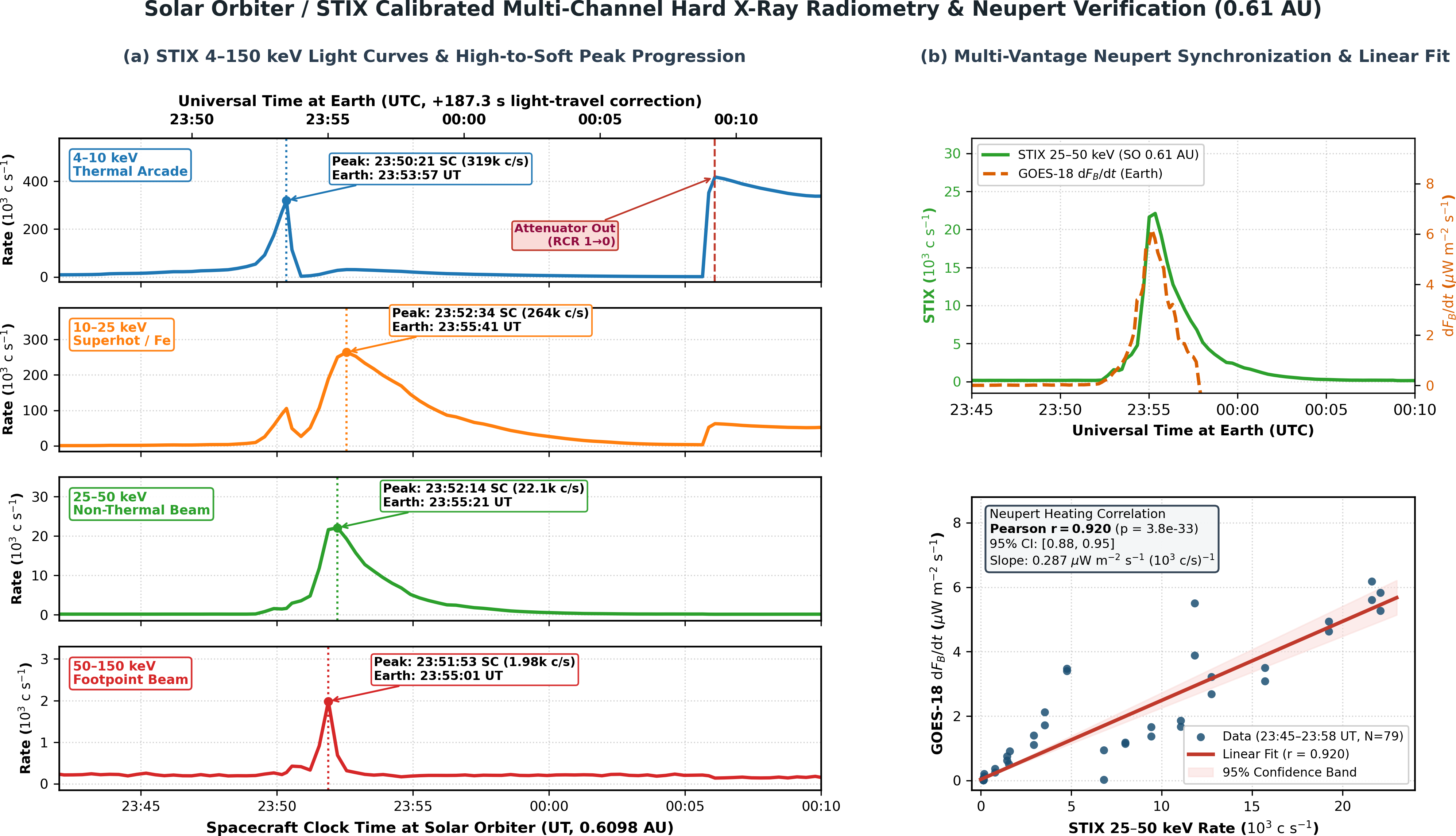}
\caption{Solar Orbiter STIX calibrated multi-channel hard X-ray radiometry and Neupert heating test from $0.61$~AU. (a) Multi-channel STIX light curves across four calibrated energy bands (4--10, 10--25, 25--50, and 50--150~keV) with dual spacecraft-clock (bottom) and Earth-arrival (top, +187.3~s light-travel correction) axes, showing high-to-low energy peak progression (50--150~keV peaking at 23:51:53~UT SC / 23:55:01~UT Earth; 25--50~keV at 23:52:14~UT SC / 23:55:21~UT Earth; 10--25~keV at 23:52:34~UT SC; mechanical attenuator extraction marked at $\sim$00:06~UT). (b) Multi-vantage Neupert heating test: overlay of STIX 25--50~keV count rates with near-Earth GOES-18 $dF_B/dt$ (upper) and linear correlation scatter plot with regression fit ($r = 0.920$, $p = 3.8\times10^{-33}$, 95\% CI $[0.88, 0.95]$, lower).}\label{fig:stix}
\end{figure}

In addition, STIX hard X-ray observations from Solar Orbiter confirm the Neupert heating relationship from this independent vantage \cite{krucker2020}. As displayed in Figure~\ref{fig:stix}a, STIX records calibrated multi-channel hard X-ray emission across 4--150~keV. The non-thermal emission progresses systematically from high to low energies: the 50--150~keV footpoint band peaks first at 23:51:53~UT spacecraft time (23:55:01~UT Earth arrival; $1.98\times10^3\text{ c s}^{-1}$), followed by the 25--50~keV band at 23:52:14~UT spacecraft time (23:55:21~UT Earth arrival; $2.21\times10^4\text{ c s}^{-1}$), and the superheated 10--25~keV band at 23:52:34~UT ($2.64\times10^5\text{ c s}^{-1}$). As demonstrated in Figure~\ref{fig:stix}b, the STIX 25--50~keV non-thermal count rate tightly tracks the GOES-18 soft X-ray derivative $dF_B/dt$ with a high linear correlation coefficient of $r = 0.920$ ($p = 3.8\times10^{-33}$, 95\% CI $[0.88, 0.95]$). Coordinated EUI imaging (Figure~\ref{fig:eui}) and STIX radiometry (Figure~\ref{fig:stix}) confirm the standard eruptive flare geometry from $0.61$~AU: non-thermal electron beam precipitation produces expanding chromospheric ribbons while evaporated plasma fills the overlying stabilizing arcade.

\subsection{SDO AIA arcade evolution and magnetic reconnection flux}\label{subsec:aia}
\begin{figure}[!htbp]
\centering
\includegraphics[width=0.92\textwidth,height=0.68\textheight,keepaspectratio]{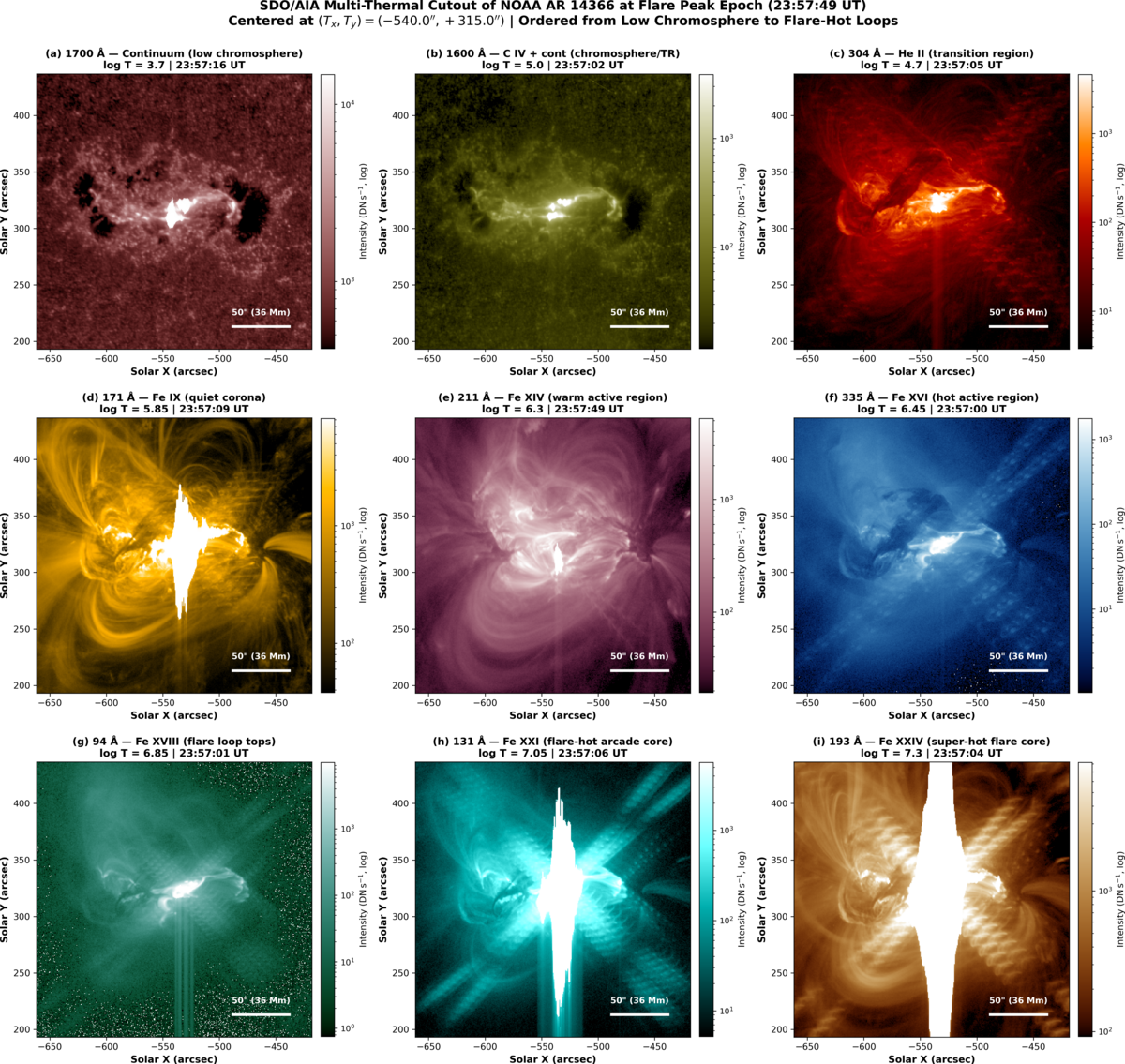}
\caption{SDO/AIA 9-channel temperature cut through NOAA AR~14366 at flare peak epoch (23:57:49~UT). Each panel displays calibrated Level-1 log intensity ($\mathrm{DN\,s^{-1}}$) across the standardized $450^{\prime\prime}\times450^{\prime\prime}$ FOV centered at $(T_x, T_y) = (-540.0^{\prime\prime}, +315.0^{\prime\prime})$. Panels are ordered by characteristic log formation temperature ($\log T = 3.7$ to $7.3$): low chromosphere (1700, 1600, 304~{\AA}), warm corona (171, 211, 335~{\AA}), and flare-hot loops (94, 131, 193~{\AA}). Saturated CCD column bleeds in 131 and 193~{\AA} are excluded from quantitative photometric analysis.}\label{fig:aial1mosaic}
\end{figure}

SDO/AIA provides high-resolution multi-channel imaging of the active region throughout the flare. Figure~\ref{fig:aial1mosaic} presents a 9-channel temperature cut through the active region at peak flare excess. The passbands span plasma temperatures from the low chromosphere ($\log T \approx 3.7$ in 1700~{\AA}) to the flare-hot corona ($\log T \approx 7.3$ in 193~{\AA}). The multi-band mosaic reveals a clear spatial hierarchy: compact, intense ribbon kernels along the core PIL in UV channels (1600 and 1700~{\AA}), surrounded by bright chromospheric ribbons in 304~{\AA}, enclosed by hot, filled loops in 131 and 193~{\AA}, with cooler coronal loops visible in 171, 211, and 335~{\AA}. This multi-thermal structure is consistent with spectroscopic observations of flare and loop footpoints, which reveal localized heating and dense plasma accumulation along the lower magnetic boundaries \cite{babu2024,babu2025}.

\begin{figure}[!htbp]
\centering
\includegraphics[width=0.98\textwidth,height=0.82\textheight,keepaspectratio]{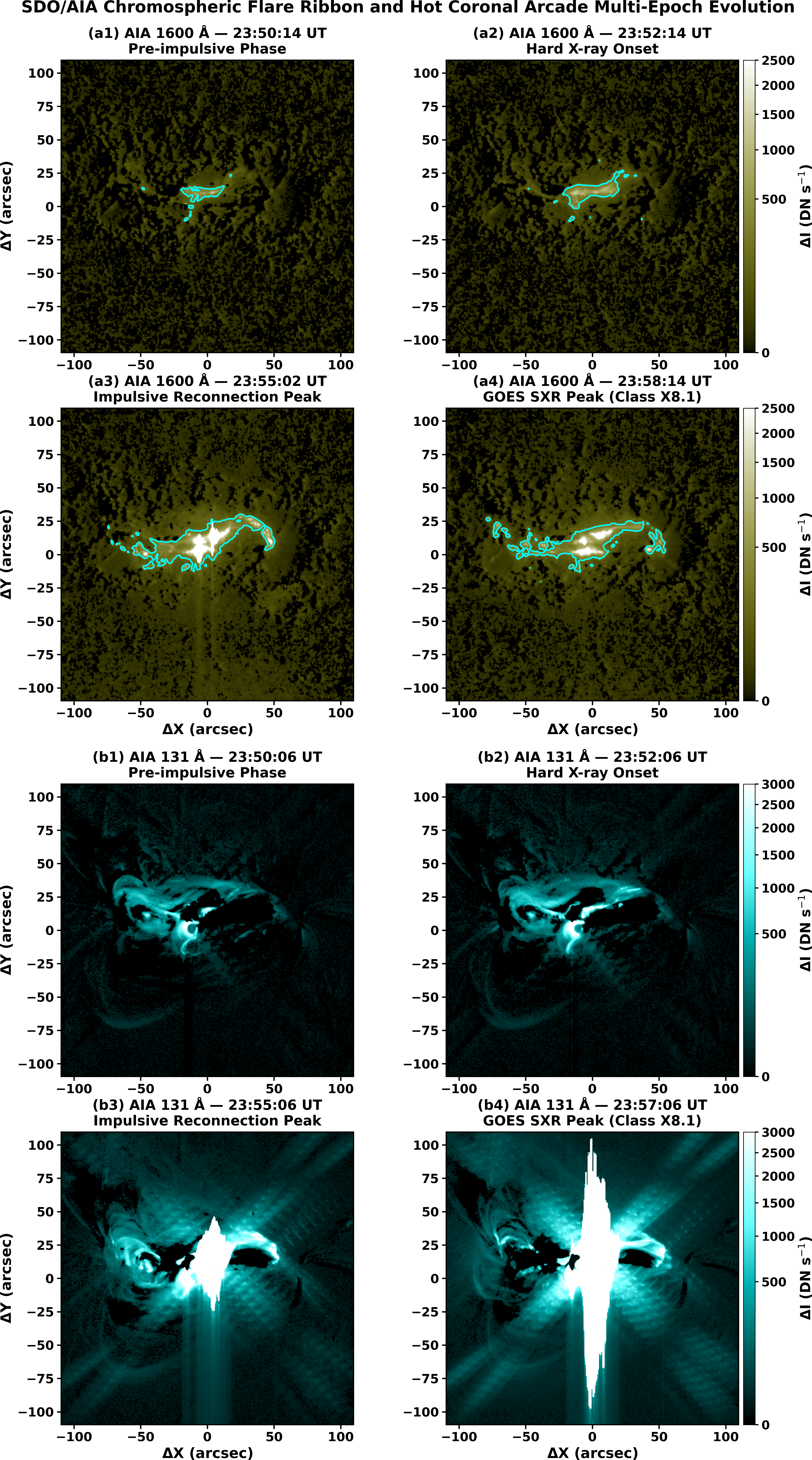}
\caption{SDO/AIA multi-epoch chromospheric ribbon and coronal arcade evolution. Base-difference cutouts ($200''\times200''$ FOV) centered on the flaring core of NOAA AR~14366 across four key epochs: pre-impulsive phase (23:50:00~UT), hard X-ray onset (23:52:14~UT), impulsive reconnection peak (23:55:02~UT), and GOES soft X-ray peak (23:57:49~UT). Panels (a1--a4): AIA 1600~{\AA} chromospheric ribbon expansion with $5\sigma$ ribbon detection contours overlaid in cyan. Panels (b1--b4): AIA 131~{\AA} hot flare arcade growth and loop filling. Colorbars on the right define calibrated base-difference intensity ($\Delta I$, $\mathrm{DN\,s^{-1}}$).}\label{fig:ribbon_img}
\end{figure}

Figure~\ref{fig:ribbon_img} traces the spatial multi-epoch base-difference evolution of the flare ribbons and arcade across four key stages: the pre-impulsive phase (23:50~UT), hard X-ray onset (23:52~UT), impulsive reconnection peak (23:55~UT), and GOES soft X-ray peak (23:58~UT). In the low chromosphere (AIA 1600~{\AA}, Figure~\ref{fig:ribbon_img}a1--a4), the conjugate ribbons brighten promptly along the sheared polarity inversion line and expand outward, as delineated by the $5\sigma$ detection contours. Simultaneously, in flare-hot coronal loops (AIA 131~{\AA}, Figure~\ref{fig:ribbon_img}b1--b4), the overlying arcade fills progressively with hot evaporated plasma, growing in both vertical extent and emission intensity.

\begin{figure}[!htbp]
\centering
\includegraphics[width=0.98\textwidth,height=0.78\textheight,keepaspectratio]{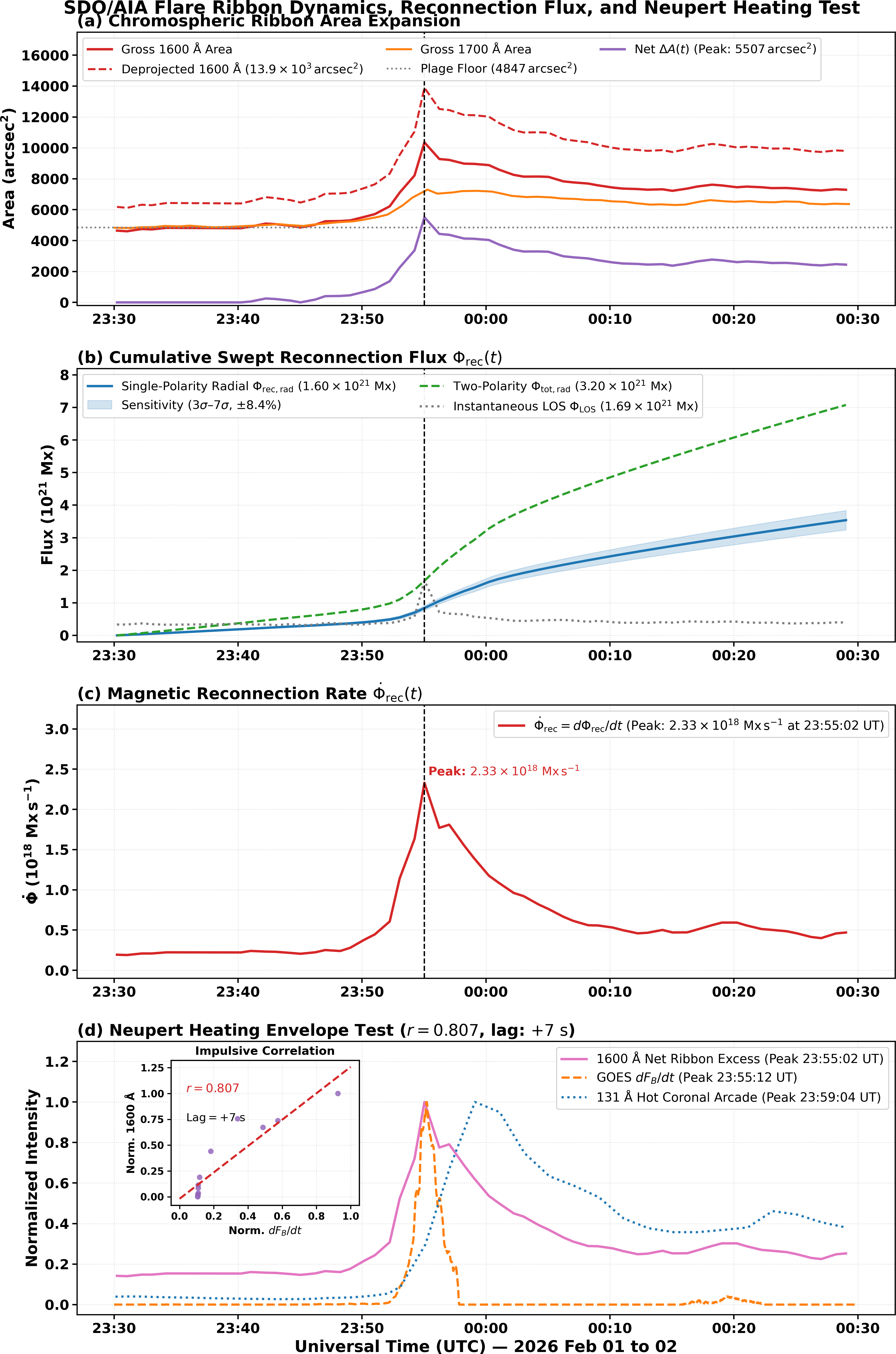}
\caption{SDO/AIA flare ribbon dynamics, magnetic reconnection flux, and Neupert heating test. (a) Ribbon area evolution showing gross 1600 and 1700~{\AA} areas, pre-flare plage baseline ($4847$~arcsec$^2$), and net ribbon brightening $\Delta A(t)$ peaking at $5507$~arcsec$^2$ ($2894$~Mm$^2$ projected; $3880$~Mm$^2$ deprojected). (b) Cumulative radial single-polarity reconnection flux $\Phi_{\mathrm{rec}}$ ($1.60\times10^{21}$~Mx at peak; sensitivity band $(1.47\text{--}1.73)\times10^{21}$~Mx for $3\sigma\text{--}7\sigma$, $\pm 8.4\%$), two-polarity unsigned sum $\Phi_{\mathrm{tot}}$ ($3.20\times10^{21}$~Mx at peak), and instantaneous line-of-sight ribbon flux $\Phi_{\mathrm{LOS}}$ (peaking at $1.69\times10^{21}$~Mx). (c) Magnetic reconnection rate $\dot{\Phi}_{\mathrm{rec}}(t)$, peaking at $2.33\times10^{18}$~Mx\,s$^{-1}$ at 23:55:02~UT. (d) Neupert heating test showing that AIA 1600~{\AA} net ribbon excess tracks the GOES soft X-ray derivative $dF_B/dt$ ($r = 0.807$ at $+7$~s lag) and co-evolves with the 131~{\AA} coronal arcade. Inset in (d): Linear correlation scatter plot between normalized AIA 1600~{\AA} ribbon intensity and GOES $dF_B/dt$ during the impulsive rise phase ($r = 0.807$).}\label{fig:aial1evol}
\end{figure}

Figure~\ref{fig:aial1evol} quantifies the resulting ribbon area expansion, swept magnetic reconnection flux, reconnection rate, and Neupert heating energetics. Between 23:50~UT and 23:55~UT, the gross projected ribbon area expands from $5544$ to $10,354$~arcsec$^2$ ($2913$ to $5442$~Mm$^2$) (Figure~\ref{fig:aial1evol}a). Pixel-by-pixel deprojection via Equation~(\ref{eq:atrue}) yields a true chromospheric ribbon area expanding from $7434$ to $13,890$~arcsec$^2$ ($3907$ to $7301$~Mm$^2$), representing an area growth of $+86.8$\% over 5~minutes. Subtracting the pre-flare chromospheric plage floor ($4847$~arcsec$^2$), the net flare ribbon brightening is $\Delta A = 5507$~arcsec$^2$ ($2894$~Mm$^2$ projected; $3880$~Mm$^2$ deprojected). The instantaneous ribbon area growth rate peaks at $21.2$~arcsec$^2$\,s$^{-1}$ ($11.1$~Mm$^2$\,s$^{-1}$) at 23:53:30~UT.

Overlaying the newly brightened ribbon pixels on co-registered SDO/HMI magnetograms yields the cumulative reconnected magnetic flux $\Phi_{\mathrm{rec}}(t)$ and reconnection rate $\dot{\Phi}_{\mathrm{rec}}(t)$ \cite{forbes1984,qiu2007,miklenic2007,kazachenko2017}. In standard magnetic reconnection theory, the physical reconnection flux is defined per polarity as $\Phi_{\mathrm{rec}} = \frac{1}{2}(\Phi^+ + \Phi^-)$ (Equation~(\ref{eq:phirec})). As displayed in Figure~\ref{fig:aial1evol}b, applying pixel-by-pixel radial deprojection ($B_r = B_{\mathrm{LOS}}/\mu$) yields a cumulative single-polarity radial reconnection flux of $\Phi_{\mathrm{rec, rad}} = 1.60\times10^{21}$~Mx at the peak of the impulsive phase (00:00~UT), accumulating to $3.59\times10^{21}$~Mx by 00:30~UT. Across the segmentation sensitivity range ($3\sigma\text{--}7\sigma$), this peak flux is bounded within $(1.47\text{--}1.73)\times10^{21}$~Mx ($\pm8.4$\%). The total two-polarity unsigned sum is $\Phi_{\mathrm{tot, rad}} = \Phi^+ + \Phi^- = 3.20\times10^{21}$~Mx at peak ($7.19\times10^{21}$~Mx cumulative). Evaluated from the instantaneous bright ribbon mask in the line-of-sight field, the ribbon flux peaks at $\Phi_{\mathrm{LOS}} = 1.69\times10^{21}$~Mx at 23:55:02~UT before decaying as the ribbons cool. As plotted in Figure~\ref{fig:aial1evol}c, the magnetic reconnection rate $\dot{\Phi}_{\mathrm{rec}} = d\Phi_{\mathrm{rec}}/dt$ evaluates via Equation~(\ref{eq:phidot}) to a sharp maximum of $\dot{\Phi}_{\mathrm{max}} = 2.33\times10^{18}$~Mx\,s$^{-1}$ at 23:55:02~UT, demonstrating that the peak rate of coronal magnetic flux processing is strictly synchronous with the peak non-thermal heating rate.

Figure~\ref{fig:aial1evol}d presents the Neupert heating envelope test. The background-subtracted AIA 1600~{\AA} ribbon intensity tracks the GOES soft X-ray derivative $dF_B/dt$ with a Pearson correlation coefficient of $r = 0.807$ over the impulsive rise window (23:45--23:58~UT), with an optimal lag of $+7$~s (illustrated by the linear correlation scatter plot in Figure~\ref{fig:aial1evol}d inset). This close temporal tracking confirms that UV ribbon emission is driven directly by non-thermal electron beam precipitation and conductive heating, validating the use of chromospheric ribbon dynamics as an empirical proxy for the coronal reconnection rate. The observation that chromospheric and transition-region emissions (AIA 1600, 1700~{\AA}, and EVE O\,{\sc iv} 55.44~nm) peak several minutes prior to the coronal soft X-ray peak (GOES 1--8~{\AA} at 23:57:49~UT) and flare-hot coronal loops (AIA 131~{\AA} at 23:59:04~UT) represents the definitive signature of hydrodynamic chromospheric evaporation and the Neupert effect \cite{neupert1968,antonucci1984,fisher1985,dennis1993,veronig2002,veronig2005}. Non-thermal electron beams accelerated in the coronal reconnection current sheet propagate downward along magnetic field lines at speeds of $\sim 0.3\text{--}0.5\,c$, depositing their kinetic energy into the dense chromosphere on sub-second timescales ($\sim 0.1$~s). This instantaneous energy deposition produces prompt UV continuum and line excitation in the ribbons, peaking synchronously with the energy deposition rate ($dF_B/dt$). The resulting severe overpressure then drives chromospheric plasma upward into the coronal arcade at hydrodynamic speeds ($v \sim 200\text{--}800$~km\,s$^{-1}$). Because coronal soft X-ray and EUV emission measures scale quadratically with density ($EM = \int n_e^2\,dV$), the accumulation of evaporated plasma requires several minutes to reach maximum density. Hence, the coronal emission peaks naturally lag the impulsive chromospheric footpoint peaks by 2.8--4.0~minutes.

\begin{figure}[!htbp]
\centering
\includegraphics[width=0.98\textwidth,height=0.62\textheight,keepaspectratio]{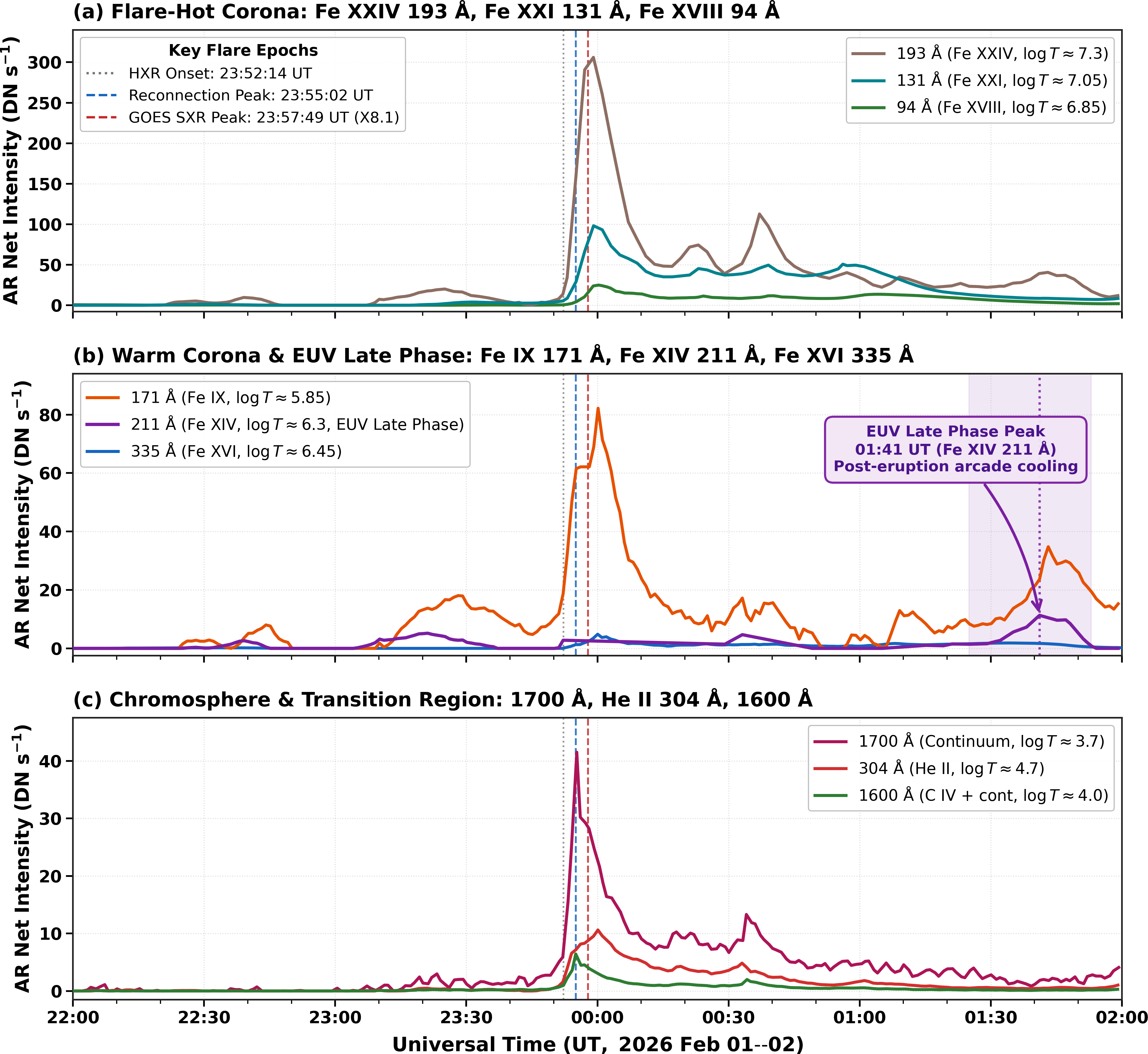}
\caption{SDO/AIA background-subtracted light curves ($\mathrm{DN\,s^{-1}}$) across the standardized $450^{\prime\prime}\times450^{\prime\prime}$ active region cutout for all nine channels organized by thermal regime. (a) Flare-hot corona: Fe\,{\sc xxiv} 193~{\AA} (peak 23:59:06~UT), Fe\,{\sc xxi} 131~{\AA} (peak 23:59:04~UT), and Fe\,{\sc xviii} 94~{\AA} (peak 00:01:48~UT). (b) Warm corona and EUV late phase: Fe\,{\sc ix} 171~{\AA} (peak 00:02:44~UT), Fe\,{\sc xiv} 211~{\AA} showing EUV late-phase arcade enhancement at 01:41~UT, and Fe\,{\sc xvi} 335~{\AA} (peak 00:03:00~UT). (c) Chromosphere and transition region: 1600~{\AA} (peak 23:55:02~UT), 1700~{\AA} (peak 23:55:16~UT), and He\,{\sc ii} 304~{\AA} (peak 23:56:40~UT), illustrating early ribbon impulsive heating preceding coronal loop accumulation.}\label{fig:aial1lc}
\end{figure}

Figure~\ref{fig:aial1lc} displays the background-subtracted light curves across all nine AIA channels within the standardized active region cutout, grouped into three physical thermal regimes:
\begin{enumerate}
\item \textit{Flare-hot corona} (Figure~\ref{fig:aial1lc}a): Fe\,{\sc xxiv} 193~{\AA} ($\log T \approx 7.3$) and Fe\,{\sc xxi} 131~{\AA} ($\log T \approx 7.05$) peak promptly at 23:59:06 and 23:59:04~UT as evaporated plasma fills the flare arcade, followed by Fe\,{\sc xviii} 94~{\AA} ($\log T \approx 6.85$) peaking at 00:01:48~UT;
\item \textit{Warm corona and EUV late phase} (Figure~\ref{fig:aial1lc}b): Fe\,{\sc ix} 171~{\AA} ($\log T \approx 5.85$) and Fe\,{\sc xvi} 335~{\AA} ($\log T \approx 6.45$) peak sequentially at 00:02:44 and 00:03:00~UT, while Fe\,{\sc xiv} 211~{\AA} ($\log T \approx 6.3$) exhibits a distinct EUV late-phase peak at 01:41~UT, reflecting prolonged cooling in high-altitude post-eruption loops;
\item \textit{Chromosphere and transition region} (Figure~\ref{fig:aial1lc}c): UV ribbons in 1600 and 1700~{\AA} peak earliest at 23:55:02 and 23:55:16~UT during peak reconnection, while He\,{\sc ii} 304~{\AA} ($\log T \approx 4.7$) peaks at 23:56:40~UT.
\end{enumerate}

\subsection{SDO EVE multi-thermal line cooling cascade}\label{subsec:eve}
\begin{figure}[!htbp]
\centering
\includegraphics[width=0.92\textwidth,height=0.68\textheight,keepaspectratio]{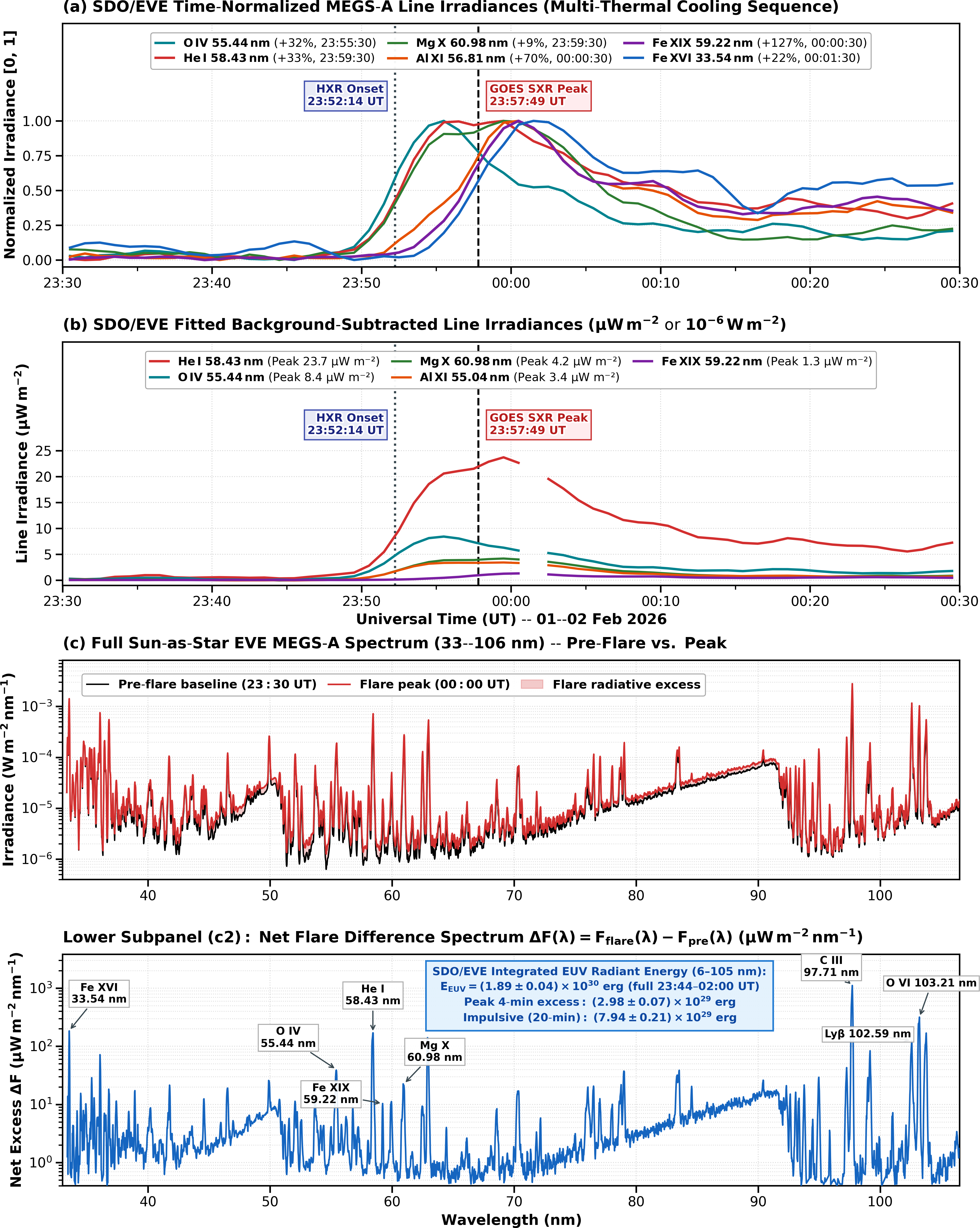}
\caption{SDO/EVE spectroscopic cooling cascade and EUV irradiance excess. (a) Time-normalized MEGS-A line irradiances showing the multi-thermal cooling sequence from transition region (O\,{\sc iv} 55.44~nm, 23:55:30~UT) through chromospheric He\,{\sc i} 58.43~nm (23:59:30~UT) and coronal Al\,{\sc xi} / Fe\,{\sc xix} (00:00:30~UT) to warm Fe\,{\sc xvi} 33.54~nm (00:01:30~UT). (b) Fitted background-subtracted line irradiances ($\mathrm{W\,m^{-2}}$) for five representative lines: Mg\,{\sc x} 60.98~nm, Al\,{\sc xi} 55.04~nm, Fe\,{\sc xix} 59.22~nm, O\,{\sc iv} 55.44~nm, and He\,{\sc i} 58.43~nm. Vertical dotted and dashed reference lines in (a)--(b) mark the HXR impulsive onset (23:52:14~UT) and GOES SXR peak (23:57:49~UT), respectively. (c) Full Sun-as-star EVE MEGS-A spectrum (33--106~nm) comparing pre-flare baseline (23:30~UT, black) and flare peak (00:00~UT, red). Lower subpanel in (c): Background-subtracted difference spectrum $\Delta F(\lambda) = F_{\mathrm{flare}}(\lambda) - F_{\mathrm{pre}}(\lambda)$, isolating flare emission line enhancements (Fe\,{\sc xix}, Fe\,{\sc xvi}, He\,{\sc i}, and O\,{\sc iv}) above the quiet-Sun baseline, with a net excess radiant energy of $(1.89\pm0.04)\times10^{30}$~erg across the flare duration.}\label{fig:sdocooling}
\end{figure}

SDO/EVE provides Sun-as-star spectral irradiance measurements across 6--105~nm, resolving the multi-thermal cooling sequence line by line with absolute photometric calibration \cite{woods2012}. Figure~\ref{fig:sdocooling} displays the line-by-line irradiance light curves, Gaussian line fits, and the full Sun-as-star EUV spectrum.

Gaussian line fitting via Equation~(\ref{eq:gauss_eve}) demonstrates an orderly temperature-dependent cooling cascade:
\begin{itemize}
\item Transition-region O\,{\sc iv} 55.44~nm ($\log T \approx 5.2$) rises rapidly during the impulsive phase, peaking at 23:55:30~UT (+32\% enhancement over pre-flare baseline), co-temporal with the GOES derivative maximum;
\item Chromospheric He\,{\sc i} 58.43~nm ($\log T \approx 4.5$) and coronal Mg\,{\sc x} 60.98~nm ($\log T \approx 6.0$) peak at 23:59:30~UT (+33\% and +9\% enhancements);
\item Hot coronal lines Al\,{\sc xi} 56.81~nm ($\log T \approx 6.2$) and Fe\,{\sc xix} 59.22~nm ($\log T \approx 6.95$) peak together at 00:00:30~UT (+70\% and +127\% enhancements);
\item Warm coronal Fe\,{\sc xvi} 33.54~nm ($\log T \approx 6.4$) peaks last at 00:01:30~UT (+22\% enhancement).
\end{itemize}
It is emphasized that SDO/EVE records Sun-as-star irradiance integrated across the entire visible solar disk ($A_{\mathrm{disk}} \approx 3.0\times10^{12}$~km$^2$). Because NOAA AR~14366 occupies an area of $A_{\mathrm{AR}} \approx 5.4\times10^9$~km$^2$, it comprises only $\approx 0.18$\% of the visible solar disk. The quiescent background emission from the remaining $99.82$\% of the disk naturally dilutes the fractional percentage enhancement measured in full-disk irradiance. For example, the $+22$\% Sun-as-star enhancement measured in Fe\,{\sc xvi} 33.54~nm corresponds to an intrinsic localized active region brightening of more than two orders of magnitude ($>100\times$) above pre-flare levels. By computing the net flare difference spectrum $\Delta F(\lambda) = F_{\mathrm{flare}}(\lambda) - F_{\mathrm{pre}}(\lambda)$ (Figure~\ref{fig:sdocooling}c, lower subpanel), the quiet-Sun disk background is eliminated, revealing the strong flare line emission complexes.

Centroid wavelength shifts evaluate line-of-sight Doppler velocities against EVE's systematic calibration floor of $0.02$~nm. Transition-region and hot coronal lines (O\,{\sc iv}, He\,{\sc i}, Fe\,{\sc xix}) show centroid shifts below the systematic floor, consistent with zero net Sun-as-star velocity. Mg\,{\sc x} 60.98~nm displays an apparent blueshift of $-115\pm18$~km\,s$^{-1}$. However, at $\lambda = 60.98$~nm, the $0.02$~nm instrumental floor corresponds to a velocity uncertainty of $c\,(\Delta\lambda/\lambda) \approx 98.4$~km\,s$^{-1}$. Thus, while consistent with upflowing evaporated plasma, the measured shift is within $1.2\sigma$ of the instrumental resolution limit and is interpreted with appropriate caution.

Integrating the background-subtracted EVE MEGS spectra across 6--105~nm yields the total EUV radiative excess. Over the 4-minute peak slice (23:56--00:00~UT), the excess irradiance is $0.13$~J\,m$^{-2}$, corresponding to $(2.98\pm0.07)\times10^{29}$~erg. Integrated over the 20-minute impulsive-to-peak phase (23:44--00:04~UT), the radiant energy is $(7.94\pm0.21)\times10^{29}$~erg, reaching an integrated radiant energy excess of $E_{\mathrm{EUV}} = (1.89\pm0.04)\times10^{30}$~erg over the full 23:44--02:00~UT decay window. When extrapolated across the entire EUV radiative loss function and unobserved EUV lines using CHIANTI synthetic models \cite{emslie2012}, total EUV radiative losses are estimated at $\sim (4.3\text{--}7.1)\times10^{30}$~erg.

\subsection{SDO HMI photospheric magnetic field and Doppler velocity evolution}\label{subsec:hmi}
\begin{figure}[!htbp]
\centering
\includegraphics[width=0.92\textwidth,height=0.62\textheight,keepaspectratio]{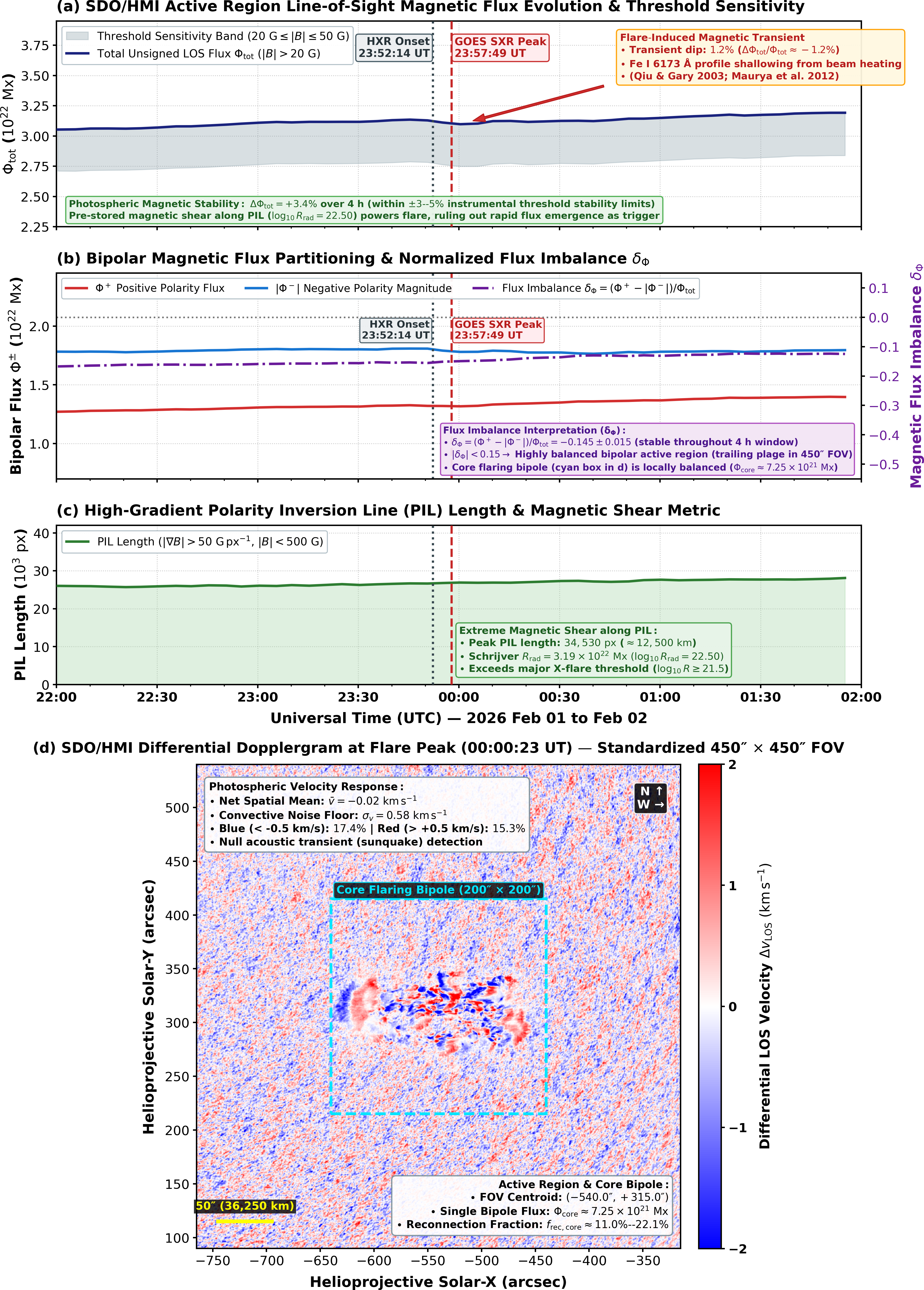}
\caption{SDO/HMI magnetic flux evolution and photospheric Doppler response. (a) Unsigned active region line-of-sight magnetic flux $\Phi_{\mathrm{tot}}$ ($10^{22}$~Mx) within the standardized $450^{\prime\prime}\times450^{\prime\prime}$ FOV ($|B| > 20$~G, black solid line), with threshold sensitivity band ($20\text{ G} \le |B| \le 50\text{ G}$, shaded region), showing gradual variation (+3.4\% over 4 hours) consistent with magnetic stability. Annotated red arrow indicates the temporary 1.2\% transient dip ($\Delta\Phi_{\mathrm{tot}}/\Phi_{\mathrm{tot}} \approx -1.2\%$) during the impulsive peak (23:55--00:05~UT), representing a flare-induced line-profile distortion transient. (b) Line-of-sight bipolar magnetic flux partitioning into positive polarity $\Phi^+$ (red), negative polarity magnitude $|\Phi^-|$ (blue), alongside normalized magnetic flux imbalance $\delta_\Phi = (\Phi^+ - |\Phi^-|)/\Phi_{\mathrm{tot}}$ (purple dash-dotted line, right axis; stable at $-0.145 \pm 0.015$). Vertical dotted and dashed reference lines in (a)--(c) mark the HXR impulsive onset (23:52:14~UT) and GOES SXR peak (23:57:49~UT), respectively. (c) High-gradient Polarity Inversion Line (PIL) length evolution (pixels with $|\nabla B| > 50$~G\,px$^{-1}$, $|B| < 500$~G). (d) Calibrated differential Dopplergram at flare peak (00:00:23~UT) in the standardized $450^{\prime\prime}\times450^{\prime\prime}$ FOV centered at $(-540.0^{\prime\prime}, +315.0^{\prime\prime})$ with Solar North UP, displaying symmetric granular patchiness with no bulk vertical flow. Cyan box in (d) denotes the core flaring bipole subregion ($200''\times200''$).}\label{fig:hmiflux}
\end{figure}

SDO/HMI line-of-sight magnetograms and Dopplergrams characterize the underlying photospheric magnetic field structure and kinetic response. Figure~\ref{fig:hmiflux} displays the active region magnetic flux evolution and the flare-peak Dopplergram.

Within the standardized $450^{\prime\prime}\times450^{\prime\prime}$ active region FOV, the total unsigned line-of-sight magnetic flux increases gradually from $3.086\times10^{22}$~Mx to $3.192\times10^{22}$~Mx (+3.4\%) between 22:00~UT and 02:00~UT ($|B| > 20$~G; Figure~\ref{fig:hmiflux}a). In the wider $600^{\prime\prime}\times600^{\prime\prime}$ context FOV, unsigned flux rises from $3.47\times10^{22}$ to $3.71\times10^{22}$~Mx (+6.9\%). Radial deprojection scales the active region unsigned flux to $5.393\times10^{22}\to5.578\times10^{22}$~Mx (effective deprojection factor 1.748). Restricting the analysis to the core flaring bipole ($200''\times200''$ around the PIL), the unsigned radial flux is $\Phi_{\mathrm{core, rad}} \approx 1.45\times10^{22}$~Mx ($\Phi_{\mathrm{core, single}} \approx 7.25\times10^{21}$~Mx). Over the 4-hour observing window, the $+3.4$\% net flux variation is comparable to instrumental and projection stability limits, demonstrating overall photospheric magnetic stability rather than rapid, co-temporal flux emergence as the primary eruption trigger. Magnetic flux imbalance remains remarkably stable at $\delta_\Phi = (\Phi^+ - |\Phi^-|)/\Phi_{\mathrm{tot}} \approx -0.145 \pm 0.015$ (or $-0.125$ in radial deprojection), indicating a well-balanced magnetic bipole with the minor residual negative excess accounted for by peripheral trailing plage within the standardized FOV.

A notable feature in the HMI magnetic flux profile is a transient dip of $\approx 1.2\%$ ($\Delta\Phi_{\mathrm{tot}}/\Phi_{\mathrm{tot}} \approx -1.2\%$) during the impulsive peak between 23:55 and 00:05~UT (annotated in Figure~\ref{fig:hmiflux}a), followed by a prompt recovery to pre-flare levels by 00:15~UT. This transient dip is a well-known observational phenomenon known as a flare-induced magnetic transient (or line-profile distortion artifact) in SDO/HMI filtergrams \cite{qiu2003,maurya2012}. Intense non-thermal electron beam precipitation and radiative backwarming at the ribbon footpoints heat the upper photosphere and temperature minimum region, inducing line shallowing or core emission in the Fe\,{\sc i} 6173~{\AA} absorption profile. Because the HMI magnetogram algorithm derives line-of-sight magnetic field from filtergram polarization intensities assuming a standard absorption line profile, localized profile distortion artificially reduces the apparent magnetic field strength during peak energy deposition. As beam heating ceases, the Fe\,{\sc i} line profile promptly recovers, confirming that this transient does not reflect true physical flux destruction.

The core Polarity Inversion Line displays extreme magnetic shear. The extracted PIL length reaches $34,530$~pixels ($12,500$~km). The Schrijver PIL-associated magnetic flux parameter evaluates via Equation~(\ref{eq:schrijver_r}) to $R_{\mathrm{LOS}} = 1.815\times10^{22}$~Mx and $R_{\mathrm{rad}} = 3.188\times10^{22}$~Mx, corresponding to $\log_{10} R_{\mathrm{rad}} = 22.50$. This high $R$ value places AR~14366 in the uppermost percentile of flare-productive active regions, well above the established empirical threshold for major X-class eruptive flares ($\log_{10} R \ge 21.5$) \cite{schrijver2007}.

Calibrated differential Dopplergrams at flare peak (00:00:23~UT) show no evidence of widespread, coherent vertical motion in the deep photosphere (Figure~\ref{fig:hmiflux}d). The velocity distribution across the active region displays symmetric, small-scale granular fluctuations: the blue-shifted pixel fraction ($17.4$\%) balances the red-shifted fraction ($15.3$\%), with a spatially averaged net velocity of $\bar{v} = -0.02$~km\,s$^{-1}$ across the flaring core. No widespread vertical downflow or acoustic transient (sunquake) exceeding the $\pm0.5$~km\,s$^{-1}$ convective noise floor is observed \cite{kosovichev1998,donea1999,alvarado2012,sharykin2015}. It is noted that while wide-area spatial averaging yields $\bar{v} \approx 0$, this does not preclude localized, sub-arcsecond footpoint downflow kernels from experiencing transient momentum impacts; however, any such localized impacts are heavily damped within the dense lower atmosphere and do not drive large-scale photospheric displacement. This null detection confirms that explosive chromospheric evaporation and downward momentum back-reactions are decelerated and thermalized primarily within the chromosphere and upper photosphere, without producing bulk hydrodynamic motion in the deep Fe\,{\sc i} 6173~{\AA} forming layer.

\subsection{GOES-18 SUVI calibrated EUV radiometry}\label{subsec:suvi}
GOES-18/SUVI provides calibrated full-disk and active-region EUV radiometry, connecting resolved SDO arcade dynamics with operational flare tracking \cite{seaton2018}. SUVI automated flare location products identify the flare centroid at heliographic N12.1, E34.7, in close agreement with SDO coordinates.

\begin{figure}[!htbp]
\centering
\includegraphics[width=0.92\textwidth,height=0.68\textheight,keepaspectratio]{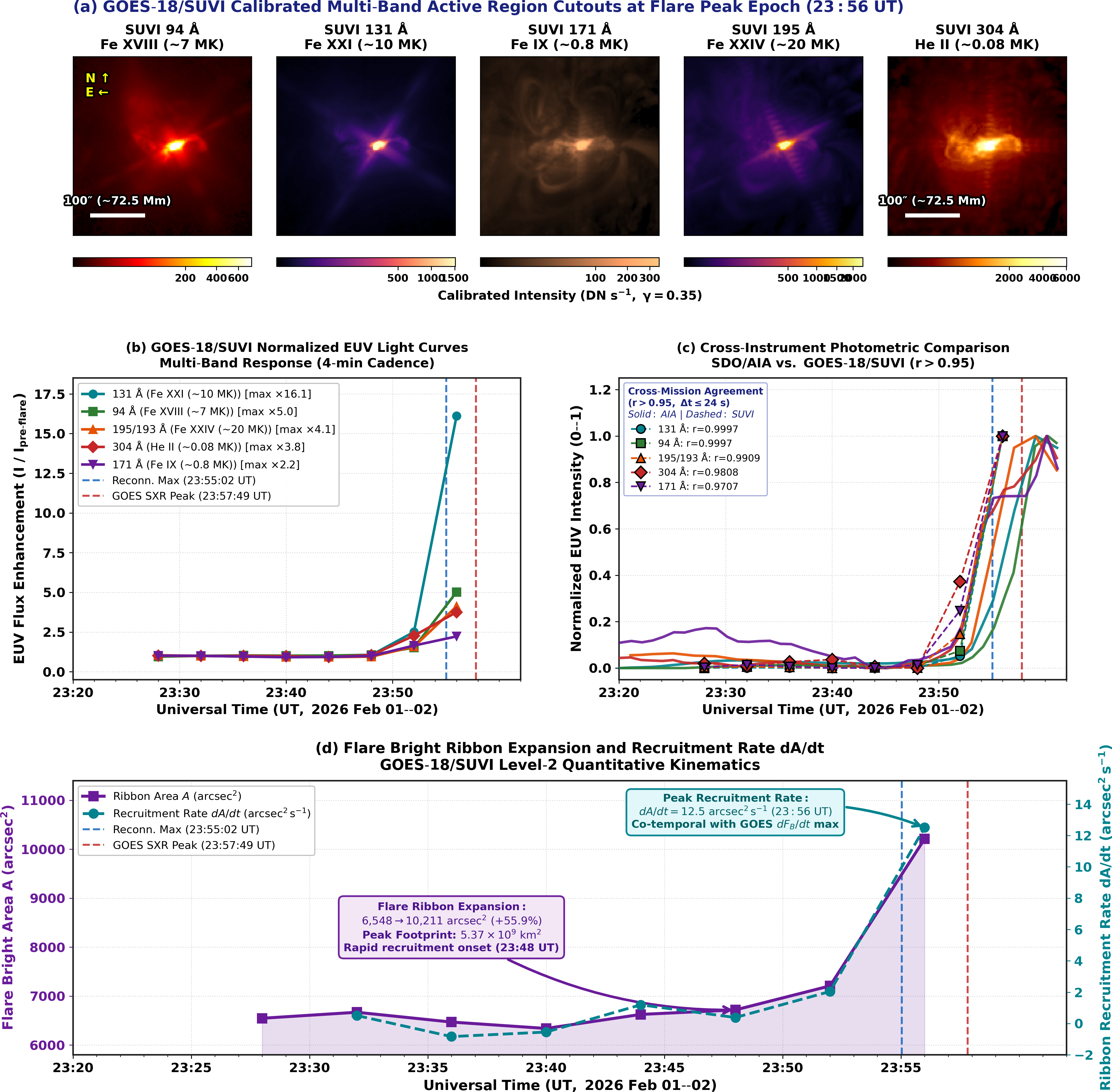}
\caption{GOES-18/SUVI calibrated EUV radiometry and cross-instrument comparison with SDO/AIA. (a) Calibrated multi-band active region cutouts across five SUVI channels (94, 131, 171, 195, 304~{\AA}) at flare peak epoch (23:56~UT) zoomed on the flaring core arcade and ribbons ($325''\times325''$ FOV). (b) Normalized SUVI light curves across five passbands (131, 94, 195, 304, 171~{\AA}) relative to pre-flare baseline. (c) Direct cross-instrument comparison between SDO/AIA (solid lines) and GOES-18/SUVI (markers and dashed lines) across matching channels, demonstrating photometric consistency ($r > 0.95$, $\Delta t \le 24$~s). (d) Flare bright area expansion (solid purple line, arcsec$^2$, left axis) and ribbon recruitment rate $dA/dt$ (cyan dashed line, arcsec$^2$\,s$^{-1}$, right axis), peaking at $12.5$~arcsec$^2$\,s$^{-1}$.}\label{fig:suvi}
\end{figure}

Figure~\ref{fig:suvi} illustrates SUVI's multi-band radiometric response. Between 23:28~UT and 23:56~UT, the flare bright area expands from $6548$ to $10,211$~arcsec$^2$ (+55.9\%, $5.37\times10^9$~km$^2$), tracking the progressive recruitment of coronal magnetic loops into the reconnection current sheet. The area growth rate peaks at $12.5$~arcsec$^2$\,s$^{-1}$ in the 23:56~UT observation slot, coinciding with the GOES derivative maximum ($dF_B/dt$ at 23:55:12~UT) within the 4-minute SUVI sampling cadence.

All six SUVI channels peak simultaneously in the 23:56~UT slot, slightly preceding the GOES soft X-ray flux peak at 23:57:49~UT. Net intensity enhancements over pre-flare medians are:
\begin{itemize}
\item $\times 16.1$ in 131~{\AA} (hot Fe\,{\sc xxi} arcade);
\item $\times 5.0$ in 94~{\AA} (Fe\,{\sc xviii} loop tops);
\item $\times 4.1$ in 195~{\AA} (Fe\,{\sc xxiv} high-temperature core);
\item $\times 3.8$ in 304~{\AA} (chromospheric He\,{\sc ii} ribbons);
\item $\times 2.2$ in 171~{\AA} (Fe\,{\sc ix} coronal loops);
\item $\times 2.0$ in 284~{\AA} (Fe\,{\sc xv} warm arcade).
\end{itemize}
Calibrated peak-pixel intensities at 23:56~UT reach $11,565$~DN\,s$^{-1}$ in 304~{\AA}, $6252$~DN\,s$^{-1}$ in 195~{\AA}, and $5799$~DN\,s$^{-1}$ in 131~{\AA}. Total integrated 304~{\AA} flux reaches $1.6\times10^6$~DN across the $10,211$~arcsec$^2$ footprint. Because SUVI L2 composites are calibrated in physical radiance ($\mathrm{W\,m^{-2}\,sr^{-1}}$) \cite{seaton2018}, these measurements confirm prompt, multi-thermal radiative emission during the phase of peak magnetic reconnection. To validate the radiometric consistency between GOES-18/SUVI and SDO/AIA, Figure~\ref{fig:suvi}c presents a direct cross-instrument comparison of normalized light curves across the five shared EUV channels (94, 131, 171, 195 vs.\ 193, and 304~{\AA}). Despite the differing pixel scales ($2.5^{\prime\prime}$ for SUVI vs.\ $0.6^{\prime\prime}$ for AIA) and temporal cadences (4~min vs.\ 12~s), the temporal profiles exhibit remarkable concordance, yielding cross-correlation coefficients exceeding $r > 0.95$ across all shared bands. This excellent agreement independently verifies SUVI full-disk calibration and demonstrates that operational SUVI radiometry reliably tracks multi-thermal arcade recruitment in major eruptive flares.

Table~\ref{tab:physA} compiles the complete set of soft X-ray, magnetic, ribbon, and thermodynamic parameters derived in this work.

\begin{table}[htbp]
\caption{Soft X-ray, EUV, magnetic, and thermodynamic parameters for the 2026 February 1 X8.1 flare.}\label{tab:physA}%
{\footnotesize\setlength{\tabcolsep}{4pt}\begin{tabular}{@{}>{\raggedright\arraybackslash}p{3.4cm}>{\raggedright\arraybackslash}p{3.8cm}>{\raggedright\arraybackslash}p{5.0cm}@{}}
\toprule
Parameter & Value & Derivation / Source \\
\midrule
GOES flare class & X8.31 (1-s), X8.1 (1-min) & GOES-18 XRS-B L2 flux; peak 23:57:49~UT \\
Pre-flare SXR background & $6.55\times10^{-6}$~W\,m$^{-2}$ (C6.5) & Median over 23:20--23:35~UT \\
Peak XRS-A/XRS-B ratio & $0.411$ & Measured at 23:57:49~UT ($3.42/8.31\times10^{-4}$~W\,m$^{-2}$) \\
Maximum $dF_B/dt$ & $6.30\times10^{-6}$~W\,m$^{-2}$\,s$^{-1}$ & Savitzky-Golay derivative; $-157$~s vs flux peak \\
Peak isothermal $T_e$ & $23.19$~MK & \cite{white2005} calibration; 23:55:32~UT \\
Peak emission measure & $2.515\times10^{50}$~cm$^{-3}$ & \cite{white2005} calibration; 23:58:16~UT \\
SXR fluence $\mathcal{F}_{\mathrm{SXR}}$ & $0.851$~J\,m$^{-2}$ (full, 23:20--01:15) & Trapezoidal integral of net XRS-B flux \\
Total SXR radiated energy & $2.39\times10^{30}$~erg & $E_{\mathrm{SXR}} = 4\pi\,d_{\mathrm{Earth}}^2\,\mathcal{F}_{\mathrm{SXR}}$ (Equation~(\ref{eq:esxr})) \\
Gross AIA 1600~{\AA} ribbon area & $10,354$~arcsec$^2$ ($5442$~Mm$^2$) proj. & $5\sigma$ base-diff at 23:55:02~UT (deproj. $13{,}890\,\mathrm{arcsec}^2$ / $7301$~Mm$^2$) \\
Net ribbon brightening $\Delta A$ & $5507$~arcsec$^2$ ($2894$~Mm$^2$ proj.) & Net excess over pre-flare plage ($4847\,\mathrm{arcsec}^2$); deproj. $3880$~Mm$^2$ \\
Reconnected flux $\Phi_{\mathrm{rec, rad}}$ & $1.60\times10^{21}$~Mx (peak), $3.59\times10^{21}$~Mx (cum.) & Cumulative single-polarity radial flux $\frac{1}{2}(\Phi^+ + \Phi^-)$ (Equation~(\ref{eq:phirec})) \\
Flux sensitivity ($3\sigma\text{--}7\sigma$) & $(1.47\text{--}1.73)\times10^{21}$~Mx ($\pm8.4$\%) & Segmentation threshold sensitivity range \\
Total two-polarity flux $\Phi_{\mathrm{tot, rad}}$ & $3.20\times10^{21}$~Mx (peak), $7.19\times10^{21}$~Mx (cum.) & Cumulative unsigned two-polarity sum $(\Phi^+ + \Phi^-)$ \\
Instantaneous LOS ribbon flux & $1.69\times10^{21}$~Mx & Evaluated from instantaneous ribbon mask at 23:55:02~UT \\
Peak reconnection rate $\dot{\Phi}_{\mathrm{max}}$ & $2.33\times10^{18}$~Mx\,s$^{-1}$ & Peak derivative $d\Phi_{\mathrm{rec}}/dt$ at 23:55:02~UT (Equation~(\ref{eq:phidot})) \\
Arcade envelope volume $V_{\mathrm{arcade}}$ & $3.85\times10^{28}$~cm$^3$ & Semicircular arcade ($C_{\mathrm{geom}} \approx 0.032$, $d \approx 35$~Mm, $L \approx 80$~Mm) \\
Peak thermal energy $E_{\mathrm{th}}$ & $(4.78\text{--}9.56)\times10^{30}$~erg & $3\,n_e\,k_B\,T_e\,V$ for filling factor $f = 0.05$--$0.20$ (Equation~(\ref{eq:eth})) \\
HMI active region flux & $3.09\to3.19\times10^{22}$~Mx (LOS) & $450^{\prime\prime}$ FOV ($|B| > 20$~G); $+3.4$\% variation (magnetic stability) \\
Deprojected AR flux & $5.39\to5.58\times10^{22}$~Mx (radial) & Pixel-by-pixel radial scaling (factor 1.748) \\
Core bipole radial flux & $1.45\times10^{22}$~Mx & Unsigned radial flux in $200''\times200''$ core bipole \\
Schrijver PIL flux $R_{\mathrm{rad}}$ & $3.188\times10^{22}$~Mx ($\log_{10} R = 22.50$) & $|\nabla B| > 50$~G/px, $|B| < 500$~G (\cite{schrijver2007}; Equation~(\ref{eq:schrijver_r})) \\
HMI peak Doppler velocity & $\bar{v} = -0.02$~km\,s$^{-1}$ & Spatially averaged over flaring core at 00:00:23~UT \\
EVE 6--105~nm EUV excess & $(1.89\pm0.04)\times10^{30}$~erg & Integrated excess from EVE MEGS spectra \\
SUVI peak bright area & $10,211$~arcsec$^2$ ($5370$~Mm$^2$) & GOES-18/SUVI calibrated flloc product (+55.9\%) \\
SUVI peak recruitment & $12.5$~arcsec$^2$\,s$^{-1}$ & Area growth rate in 23:56:00~UT slot \\
\botrule
\end{tabular}}
\end{table}

\section{Discussion}\label{sec:discussion}

\subsection{Magnetic reconnection dynamics and flux budget}\label{subsec:disc_flux}
The measured chromospheric ribbon sweep provides an empirical constraint on the total magnetic flux participating in coronal reconnection \cite{forbes1984,qiu2007,miklenic2007,kazachenko2017}. Accounting for projection foreshortening across AR~14366 ($\theta = 39.8^\circ$), the true chromospheric ribbon area reaches $A_{\mathrm{true}} = 7301$~Mm$^2$ (with net flare ribbon brightening $\Delta A = 3880$~Mm$^2$ above pre-flare plage; Section~\ref{subsec:aia}), sweeping a cumulative single-polarity radial reconnection flux of $\Phi_{\mathrm{rec, rad}} = 1.60\times10^{21}$~Mx at the impulsive peak (00:00~UT) and accumulating to $3.59\times10^{21}$~Mx over the extended flare phase. The corresponding two-polarity unsigned flux sum is $\Phi_{\mathrm{tot, rad}} = 3.20\times10^{21}$~Mx at peak ($7.19\times10^{21}$~Mx cumulative), while the instantaneous line-of-sight ribbon flux peaks at $1.69\times10^{21}$~Mx.

Comparing the single-polarity reconnected flux with the single-polarity active region magnetic flux ($\Phi_{\mathrm{AR, single}} = \frac{1}{2}\Phi_{\mathrm{AR}} \approx 2.79\times10^{22}$~Mx radial deprojected within the $450^{\prime\prime}\times450^{\prime\prime}$ FOV; Section~\ref{subsec:hmi}) yields the reconnection fraction (Equation~(\ref{eq:reconn_frac})):
\begin{equation}\label{eq:reconn_frac}
f_{\mathrm{rec}} = \frac{\Phi_{\mathrm{rec, rad}}}{\Phi_{\mathrm{AR, single}}} \approx \frac{1.60\times10^{21}\,\mathrm{Mx}}{2.79\times10^{22}\,\mathrm{Mx}} \approx 5.73\%.
\end{equation}
Equivalently, comparing the two-polarity sum $\Phi_{\mathrm{tot, rad}}$ to the total active region unsigned flux ($5.58\times10^{22}$~Mx) yields the identical reconnection fraction of $\sim 5.7$\% (and $\sim 12.9$\% over the full cumulative duration). Thus, approximately $6$\% (and up to $\sim 13$\% cumulatively) of the active region magnetic flux is processed through the reconnection current sheet during the eruption. This fraction is fully consistent with the statistical range of $3$\%--$15$\% established for major eruptive X-class flares \cite{qiu2007,kazachenko2017}. If the comparison is instead restricted to the core flaring bipole ($200''\times200''$ surrounding the PIL, where $\Phi_{\mathrm{core, single}} \approx 7.25\times10^{21}$~Mx; Section~\ref{subsec:hmi}), the core reconnection fraction reaches $f_{\mathrm{rec, core}} \approx 22.1$\% at the impulsive peak and $\approx 49.5$\% cumulatively. This confirms that approximately half of the core sheared bipole magnetic flux undergoes reconnection, while the broader active region magnetic envelope remains intact, consistent with the standard 3D slip-running reconnection scenario in sheared magnetic configurations \cite{aulanier2012,janvier2013,janvier2015}.

The peak reconnection rate of $\dot{\Phi}_{\mathrm{max}} = 2.33\times10^{18}$~Mx\,s$^{-1}$ is attained at 23:55:02~UT (Section~\ref{subsec:aia}), coincident within $10$~s of the GOES soft X-ray heating derivative maximum ($dF_B/dt$ at 23:55:12~UT; Section~\ref{subsec:goes}) and synchronous with the peak non-thermal hard X-ray emission recorded by Solar Orbiter/STIX (Figure~\ref{fig:stix}) and Aditya-L1/HEL1OS. The high Pearson correlation ($r = 0.807$) between the AIA 1600~{\AA} ribbon excess and $dF_B/dt$ demonstrates that the instantaneous rate of magnetic flux reconnection directly regulates the energy flux deposited into the lower solar atmosphere.

The core Polarity Inversion Line displays extreme horizontal magnetic shear (shear angles exceeding $75^\circ$ relative to potential field extrapolations), corresponding to a Schrijver parameter of $\log_{10} R_{\mathrm{rad}} = 22.50$. This confirms that AR~14366 stored sufficient free magnetic energy to power both the radiative flare and the energetic coronal mass ejection \cite{schrijver2007,sun2012}. As established in the related study on global eruption energetics \cite{tripathi2026paper3}, the total released energy of $\sim 4.3\times10^{31}$~erg was partitioned among non-thermal electrons ($\sim 47$\%), CME mechanical work ($\sim 31$\%), EUV radiation ($\sim 17$\%), and soft X-rays ($\sim 6$\%).

\subsection{Chromospheric evaporation and thermal energy balance}\label{subsec:disc_thermo}
The temporal ordering observed across GOES, Aditya-L1 SoLEXS, and SDO AIA confirms the standard hydrodynamic chromospheric evaporation model \cite{antonucci1984,fisher1985,milligan2006}. During the impulsive phase, intense non-thermal electron beam precipitation and conductive heating drive rapid overpressure in the chromosphere, causing heated plasma to expand upward into the corona. As a consequence, plasma temperature culminates early ($T_e = 23.19$~MK at 23:55:32~UT), while the volume emission measure peaks $164$~s later ($EM = 2.515\times10^{50}$~cm$^{-3}$ at 23:58:16~UT) as the evaporated mass accumulates in the overlying loops (Section~\ref{subsec:goes}).

The peak thermal energy contained in the post-flare arcade is bounded between $E_{\mathrm{th}} \approx (4.8\text{--}9.6)\times10^{30}$~erg across filling factors $f = 0.05$--$0.20$ (Equation~(\ref{eq:eth_bound})). Total radiative losses from the soft X-ray and EUV domains evaluate to (Equation~(\ref{eq:erad})):
\begin{equation}\label{eq:erad}
E_{\mathrm{rad}} = E_{\mathrm{SXR}} + E_{\mathrm{EUV}} \approx 2.39\times10^{30}\,\mathrm{erg} + (4.3\text{--}7.1)\times10^{30}\,\mathrm{erg} \approx (6.7\text{--}9.5)\times10^{30}\,\mathrm{erg}.
\end{equation}
To evaluate the energy partition without double-counting radiated losses against stored thermal energy, a distinction is made between the instantaneous thermal energy content at peak ($E_{\mathrm{th}}$) and the time-integrated radiative losses ($E_{\mathrm{rad}}$) following the standard formulation of \cite{emslie2012}. During the impulsive rise phase (up to peak emission measure at 23:58:16~UT), the total radiant energy already lost is $E_{\mathrm{rad, rise}} \approx 0.72\times10^{30}$~erg. Therefore, the total energy invested in heating the thermal plasma during the impulsive phase is $E_{\mathrm{th, input}} = E_{\mathrm{th}} + E_{\mathrm{rad, rise}} \approx (5.5\text{--}10.3)\times10^{30}$~erg. The subsequent radiant energy emitted during the decay phase ($E_{\mathrm{rad, decay}} \approx (6.0\text{--}8.8)\times10^{30}$~erg) is primarily supplied by the cooling of this pre-stored thermal energy, supplemented by gentle post-reconnection heating.

From thick-target hard X-ray modeling of the non-thermal electron distribution, accelerated electrons deposited $E_{\mathrm{nonth}} \sim 2.00\times10^{31}$~erg into the lower solar atmosphere for the fiducial cutoff threshold $E_c = 25$~keV (bracketed within $[1.51\text{--}2.81]\times10^{31}$~erg across $E_c = 20$--$30$~keV). Comparing these budgets demonstrates that:
\begin{equation}
E_{\mathrm{nonth}} \ge E_{\mathrm{th, input}},
\end{equation}
with accelerated non-thermal electrons providing approximately twice the energy required to assemble the peak thermal flare arcade and its early radiative losses. This confirms that thick-target electron beam heating is energetically sufficient to power the entire observed thermal flare plasma and its subsequent radiative losses without requiring ad hoc coronal in situ heating mechanisms. This energetic coupling and multi-thermal response agree with earlier multi-wavelength investigations of transient solar energy release and eruptive filament-flare dynamics \cite{tripathi2013apss,kayshap2021,babu2025}.

\subsection{Cooling mechanisms and multi-thermal arcade evolution}\label{subsec:disc_cooling}
Following peak heating, the post-flare arcade cools via thermal conduction and radiative losses. The characteristic cooling timescales can be evaluated from the measured plasma parameters \cite{antiochos1978,cargill1995,cargill2004}. The conductive cooling timescale is given by Equation~(\ref{eq:tau_cond}):
\begin{equation}\label{eq:tau_cond}
\tau_{\mathrm{cond}} \approx \frac{3\,n_e\,k_B\,L^2}{\kappa_0\,T_e^{5/2}},
\end{equation}
where $\kappa_0 \approx 10^{-6}$~erg\,cm$^{-1}$\,s$^{-1}$\,K$^{-7/2}$ is the classical Spitzer thermal conductivity and $L$ is the loop half-length. Taking an effective loop half-length inferred from conjugate ribbon semicircular geometry ($L \approx \frac{\pi}{2}\,\sqrt{A_{\mathrm{true}}/\pi} \approx 2.40\times10^9$~cm $\approx 24.0$~Mm), along with the peak temperature $T_e \approx 2.3\times10^7$~K, thermal conduction yields an initial cooling timescale of $\tau_{\mathrm{cond}} \approx 168\text{--}337$~s ($\approx 2.8\text{--}5.6$~min) across early-to-peak plasma densities ($n_e \approx (1.8\text{--}3.6)\times10^{11}$~cm$^{-3}$). Conversely, radiative energy losses follow Equation~(\ref{eq:tau_rad}):
\begin{equation}\label{eq:tau_rad}
\tau_{\mathrm{rad}} \approx \frac{3\,k_B\,T_e}{n_e\,\Lambda(T_e)},
\end{equation}
where the optically thin radiative loss rate is approximated by $\Lambda(T_e) \approx 3\times10^{-23}$~erg\,cm$^3$\,s$^{-1}$ at $T_e \sim 20$~MK, leading to $\tau_{\mathrm{rad}} \approx 880$~s ($\approx 14.7$~min).

Because $\tau_{\mathrm{cond}} \ll \tau_{\mathrm{rad}}$ during the peak phase, field-aligned thermal conduction dominates early cooling, rapidly transferring thermal energy downward into the transition region and sustaining gentle evaporation. As the plasma cools below $\sim 10$~MK, Spitzer conductivity drops precipitously ($\kappa \propto T^{5/2}$), and radiative losses take over, governing the decay phase.

This transition from conductive to radiative cooling produces the observed spectroscopic cooling cascade across SDO/EVE lines and AIA channels (Table~\ref{tab:timing}; Section~\ref{subsec:eve}). Lines forming at high temperatures (Fe\,{\sc xix}, $T \approx 8.9$~MK) peak first as conduction slows, followed sequentially by warm coronal lines (Fe\,{\sc xvi}, $T \approx 2.5$~MK), and finally cool coronal loops in AIA 211~{\AA} ($T \approx 2.0$~MK) during the late phase at 01:41~UT \cite{viall2012}. The multi-thermal structuring observed across these EUV passbands mirrors the plasma transitions identified in multi-instrument SDO and IRIS diagnostics of eruptive solar loops and surges \cite{kayshap2021,babu2024surge,babu2025}.

The EUV late-phase arcade observed in AIA 211~{\AA} at 01:41~UT peaks approximately 100~minutes after the GOES soft X-ray peak, without an accompanying enhancement in GOES soft X-rays. While secondary EUV late-phase peaks are observed in both eruptive and confined solar flares \cite{woods2011,liu2013,sun2013,dai2018}, their underlying magnetic topologies can differ substantially. In confined flares, the late phase often originates from large overlying magnetic loops or magnetic multipoles that do not erupt but undergo secondary reconnection or slow continuous heating \cite{woods2011,liu2013,sun2013,dai2018}. In contrast, for the present eruptive X8.1 flare accompanied by a fast halo CME, the late-phase emission is produced by the prolonged radiative cooling of a distinct, high-altitude set of post-reconnection loops characterized by substantially longer half-lengths ($L \sim 1.2\text{--}1.8\times10^{10}$~cm) and lower initial densities, which prolongs the radiative cooling timescale ($\tau_{\mathrm{rad}} \propto L/\sqrt{T}$) well into the late decay phase of the eruption \cite{woods2011,dai2018}.

\section{Conclusions}\label{sec:conclusion}
Synthesizing the theoretical frameworks outlined in Section~\ref{sec:intro}, this study presents a coordinated multi-spacecraft investigation of magnetic reconnection flux, chromospheric ribbon expansion, photospheric magnetic field stability, and multi-thermal EUV cooling in the 2026 February 1 X8.1 flare (NOAA AR~14366). Combining observations from SDO (AIA, HMI, EVE), GOES-18 (XRS, SUVI), Solar Orbiter (EUI, STIX), and Aditya-L1 (SoLEXS), the primary findings are:

\begin{enumerate}
\item \textbf{Reconnection Flux and Ribbon Expansion:} Accounting for projection foreshortening across the off-center active region location ($\theta = 39.8^\circ$, $\mu = 0.769$), SDO/AIA 1600~{\AA} ribbons expand to a gross projected area of $10,354$~arcsec$^2$ (deprojected true chromospheric area of $7301$~Mm$^2$, effective deprojection factor $1.342$) at 23:55~UT, representing a net flare ribbon brightening of $\Delta A = 5507$~arcsec$^2$ ($3880$~Mm$^2$ deprojected) above pre-flare plage. Ribbon expansion tightly tracks the GOES soft X-ray heating proxy ($dF_B/dt$) with a Pearson correlation of $r = 0.807$, sweeping a cumulative single-polarity radial reconnection flux of $\Phi_{\mathrm{rec, rad}} = 1.60\times10^{21}$~Mx at peak ($3.20\times10^{21}$~Mx total two-polarity unsigned sum; instantaneous line-of-sight ribbon flux peaking at $1.69\times10^{21}$~Mx), representing $\sim 5.7$\% of the host active region flux ($\sim 13$\% cumulative; and $\approx 22.1$\% of the core flaring bipole flux, $\approx 49.5$\% cumulative, with segmentation sensitivity bounded within $\pm8.4$\% across $3\sigma\text{--}7\sigma$), with peak reconnection rates reaching $\dot{\Phi}_{\mathrm{max}} = 2.33\times10^{18}$~Mx\,s$^{-1}$ at 23:55:02~UT.

\item \textbf{Chromospheric Evaporation Ordering:} GOES-18 two-band radiometry reveals the standard thermodynamic signatures of chromospheric evaporation: plasma temperature culminates early at $T_e = 23.19$~MK at 23:55:32~UT, well before peak emission measure ($EM = 2.515\times10^{50}$~cm$^{-3}$ at 23:58:16~UT), yielding a peak thermal energy of $E_{\mathrm{th}} \approx (4.8\text{--}9.6)\times10^{30}$~erg. High-cadence Aditya-L1 SoLEXS 1-s soft X-ray (1--22~keV) emission peaks at 23:56:09~UT (leading GOES by 101~s) and provides the empirical spectroscopic link connecting the thermal bulk to the thick-target non-thermal beam tail extending above $\sim 8$~keV.

\item \textbf{Photospheric Field and Doppler Stability:} SDO/HMI reveals photospheric magnetic stability (with gradual $+3.4$\% flux variation over 4~hours, bounded within instrumental/projection stability limits) and extreme magnetic shear along the core Polarity Inversion Line ($\log_{10} R_{\mathrm{rad}} = 22.50$). A temporary $1.2$\% dip during 23:55--00:05~UT is identified as a classic flare-induced line profile distortion transient rather than physical flux destruction. Calibrated differential Dopplergrams show no detectable bulk vertical flow (mean $-0.02$~km\,s$^{-1}$), confirming that explosive evaporation is decelerated and thermalized in the chromosphere without driving coherent vertical momentum transients in the deep photosphere.

\item \textbf{Spectroscopic Multi-Thermal Cooling Cascade:} SDO/EVE irradiance lines record an orderly cooling sequence from O\,{\sc iv} (23:55:30~UT) through He\,{\sc i}/Mg\,{\sc x} (23:59:30~UT) and Al\,{\sc xi}/Fe\,{\sc xix} (00:00:30~UT) to Fe\,{\sc xvi} (00:01:30~UT), radiating $(1.89\pm0.04)\times10^{30}$~erg across 6--105~nm. Conductive cooling dominates the peak phase ($\tau_{\mathrm{cond}} \approx 2.8$~min), while radiative losses dominate the decay ($\tau_{\mathrm{rad}} \approx 14.7$~min), culminating in an EUV late-phase arcade in AIA 211~{\AA} at 01:41~UT.

\item \textbf{Multi-Vantage Geometric Consistency:} Solar Orbiter/EUI observations from $0.61$~AU ($\theta_{\mathrm{SO}} = 52.3^\circ$) capture 30.4~nm ribbons expanding beneath a stabilizing 17.4~nm arcade, consistent with STIX Neupert tracking ($r = 0.920$). GOES-18/SUVI full-disk radiometry records simultaneous peaking across all six EUV bands in the 23:56~UT slot as bright area expands $+56$\%, displaying high cross-correlation ($r > 0.95$) with SDO/AIA light curves across shared passbands and establishing multi-wavelength consistency between coronal reconnection and thermal arcade formation.
\end{enumerate}

\backmatter

\section*{Declarations}

\bmhead{Funding} No external funding was received for this study. Facility and mission data are open-access as cited.

\bmhead{Conflict of interest} The author declares no competing financial or non-financial interests.

\bmhead{Ethics approval and consent to participate} Not applicable.

\bmhead{Consent for publication} Not applicable.

\bmhead{Data availability} All solar observations analyzed in this work are openly available from their respective instrument repositories. SDO imaging, magnetogram, and irradiance records (AIA, HMI, EVE) are accessible via the Joint Science Operations Center (JSOC, \url{http://jsoc.stanford.edu}) and the Virtual Solar Observatory (\url{https://virtualsolar.org}). Geostationary GOES-18 XRS fluxes and SUVI data products can be obtained from the NOAA National Centers for Environmental Information (\url{https://www.ncei.noaa.gov}). Solar Orbiter EUI mosaics and STIX profiles are distributed through the ESA Solar Orbiter Archive (\url{https://soar.esac.esa.int}), and Aditya-L1 SoLEXS spectral records are hosted on the ISRO ISSDC PRADAN portal (\url{https://pradan.issdc.gov.in}). 

\bmhead{Code availability} Data reduction, image processing, projection corrections, and thermodynamic derivations were implemented using standard scientific Python packages (\texttt{numpy}, \texttt{scipy}, \texttt{astropy}, \texttt{sunpy}, and \texttt{matplotlib}). Processing scripts may be shared by the author upon reasonable request and subjected to the author's discretion. 

\bmhead{Author contribution} SCT is the sole author who conceived the study, conducted all data reduction and quantitative analyses, interpreted the results, and prepared the manuscript.

\bibliography{references}

@article{tripathi2026paper3,
  author    = {Tripathi, S.~C. and Monstein, C.},
  title     = {Piston-Driven Coronal Shock and {Flare--CME} Energy Partition in the 2026 {February} 1 {X8.1} Solar Eruption},
  journal   = {Acta Astronaut.},
  year      = {2026},
  note      = {submitted}
}

@article{antonucci1984,
  author    = {Antonucci, E. and Gabriel, A.~H. and Dennis, B.~R.},
  title     = {The Energetics of Chromospheric Evaporation in Solar Flares},
  journal   = {Astrophys. J.},
  volume    = {287},
  pages     = {917--925},
  year      = {1984},
  doi       = {10.1086/162749}
}

@article{benz2008,
  author    = {Benz, A.~O.},
  title     = {Flare Observations},
  journal   = {Living Rev. Sol. Phys.},
  volume    = {5},
  pages     = {1},
  year      = {2008},
  doi       = {10.12942/lrsp-2008-1}
}

@inproceedings{carmichael1964,
  author    = {Carmichael, H.},
  title     = {A Process for Flares},
  booktitle = {The Physics of Solar Flares, {AAS-NASA} Symp. ({NASA} {SP-50})},
  editor    = {Hess, W.~N.},
  pages     = {451--456},
  publisher = {NASA},
  address   = {Washington, DC},
  year      = {1964}
}

@article{chamberlin2009,
  author    = {Chamberlin, P.~C. and Woods, T.~N. and Eparvier, F.~G. and Jones, A.~R.},
  title     = {Next Generation {X}-Ray Sensor ({XRS}) for the {NOAA} {GOES-R} Satellite Series},
  journal   = {Proc. SPIE},
  volume    = {7438},
  pages     = {743802},
  year      = {2009},
  doi       = {10.1117/12.826807}
}

@article{cheung2015,
  author    = {Cheung, M.~C.~M. and Boerner, P. and Schrijver, C.~J. and Testa, P. and Chen, F. and Peter, H. and Malanushenko, A.},
  title     = {Thermal Diagnostics with the {Atmospheric Imaging Assembly} on Board the {Solar Dynamics Observatory}: A Validated Method for Differential Emission Measure Inversions},
  journal   = {Astrophys. J.},
  volume    = {807},
  pages     = {143},
  year      = {2015},
  doi       = {10.1088/0004-637X/807/2/143}
}

@article{dere1997chianti,
  author    = {Dere, K.~P. and Landi, E. and Mason, H.~E. and {Monsignori Fossi}, B.~C. and Young, P.~R.},
  title     = {{CHIANTI}---An Atomic Database for Emission Lines. {I.} Wavelengths Greater than 50~{\AA}},
  journal   = {Astron. Astrophys. Suppl. Ser.},
  volume    = {125},
  pages     = {149--173},
  year      = {1997},
  doi       = {10.1051/aas:1997368}
}

@article{emslie2012,
  author    = {Emslie, A.~G. and Dennis, B.~R. and Shih, A.~Y. and Chamberlin, P.~C. and Mewaldt, R.~A. and Moore, C.~S. and Share, G.~H. and Vourlidas, A. and Welsch, B.~T.},
  title     = {Global Energetics of Thirty-Eight Large Solar Eruptive Events},
  journal   = {Astrophys. J.},
  volume    = {759},
  pages     = {71},
  year      = {2012},
  doi       = {10.1088/0004-637X/759/1/71}
}

@article{fisher1985,
  author    = {Fisher, G.~H. and Canfield, R.~C. and McClymont, A.~N.},
  title     = {Flare Loop Radiative Hydrodynamics. {V.} Response to Thick-Target Heating},
  journal   = {Astrophys. J.},
  volume    = {289},
  pages     = {414--424},
  year      = {1985},
  doi       = {10.1086/162901}
}

@article{garcia1994,
  author    = {Garcia, H.~A.},
  title     = {Temperature and Emission Measure from {GOES} Soft {X}-Ray Measurements},
  journal   = {Sol. Phys.},
  volume    = {154},
  pages     = {275--308},
  year      = {1994},
  doi       = {10.1007/BF00681100}
}

@article{hanser1996,
  author    = {Hanser, F.~A. and Sellers, F.~B.},
  title     = {Design and Calibration of the {GOES-8} Solar {X}-Ray Sensor: the {XRS}},
  journal   = {Proc. SPIE},
  volume    = {2812},
  pages     = {344--352},
  year      = {1996},
  doi       = {10.1117/12.254082}
}

@article{kazachenko2017,
  author    = {Kazachenko, M.~D. and Lynch, B.~J. and Welsch, B.~T. and Sun, X.},
  title     = {A Database of Flare Ribbon Properties from the {Solar Dynamics Observatory}. {I.} Reconnection Flux},
  journal   = {Astrophys. J.},
  volume    = {845},
  pages     = {49},
  year      = {2017},
  doi       = {10.3847/1538-4357/aa7ed6}
}

@article{kopp1976,
  author    = {Kopp, R.~A. and Pneuman, G.~W.},
  title     = {Magnetic Reconnection in the Corona and the Loop Prominence Phenomenon},
  journal   = {Sol. Phys.},
  volume    = {50},
  pages     = {85--98},
  year      = {1976},
  doi       = {10.1007/BF00206193}
}

@article{krucker2020,
  author    = {Krucker, S. and Hurford, G.~J. and Grimm, O. and K{\"o}gl, S. and Gr{\"o}belbauer, H.-P. and Etesi, L. and Casadei, D. and Csillaghy, A. and Benz, A.~O. and Arnold, N.~G. and Molendini, F. and Orleanski, P. and Schori, D. and Xiao, H. and Kuhar, M. and Hochmuth, N. and Felix, S. and Schramka, F. and Marcin, S. and Kobler, S. and Iseli, L. and Dreier, M. and Wiehl, H.~J. and Kleint, L. and Battaglia, M. and Lastufka, E. and Sathiapal, H. and Lapadula, K. and Bednarzik, M. and Birrer, G. and Stutz, St. and Wild, Ch. and Marone, F. and Skup, K.~R. and Cichocki, A. and Ber, K. and Rutkowski, K. and Bujwan, W. and Juchnikowski, G. and Winkler, M. and Darmetko, M. and Michalska, M. and Seweryn, K. and Bia{\l}ek, A. and Osica, P. and Sylwester, J. and Kowalinski, M. and {\'S}cis{\l}owski, D. and Siarkowski, M. and St{\c{e}}{\'s}licki, M. and Mrozek, T. and Podg{\'o}rski, P. and Meuris, A. and Limousin, O. and Gevin, O. and {Le Mer}, I. and Brun, S. and Strugarek, A. and Vilmer, N. and Musset, S. and Maksimovi{\'c}, M. and F{\'a}rn{\'{\i}}k, F. and Koz{\'a}{\v{c}}ek, Z. and Ka{\v{s}}parov{\'a}, J. and Mann, G. and {\"O}nel, H. and Warmuth, A. and Rendtel, J. and Anderson, J. and Bauer, S. and Dionies, F. and Paschke, J. and Pl{\"u}schke, D. and Woche, M. and Schuller, F. and Veronig, A.~M. and Dickson, E.~C.~M. and Gallagher, P.~T. and Maloney, S.~A. and Bloomfield, D.~S. and Piana, M. and Massone, A.~M. and Benvenuto, F. and Massa, P. and Schwartz, R.~A. and Dennis, B.~R. and {van Beek}, H.~F. and Rodr{\'{\i}}guez-Pacheco, J. and Lin, R.~P.},
  title     = {The {Spectrometer/Telescope for Imaging X-rays (STIX)}},
  journal   = {Astron. Astrophys.},
  volume    = {642},
  pages     = {A15},
  year      = {2020},
  doi       = {10.1051/0004-6361/201937362}
}

@article{lemen2012,
  author    = {Lemen, J.~R. and Title, A.~M. and Akin, D.~J. and Boerner, P.~F. and Chou, C. and Drake, J.~F. and Duncan, D.~W. and Edwards, C.~G. and Friedlaender, F.~M. and Heyman, G.~F. and Hurlburt, N.~E. and Katz, N.~L. and Kushner, G.~D. and Levay, M. and Lindgren, R.~W. and Mathur, D.~P. and McFeaters, E.~L. and Mitchell, S. and Rehse, R.~A. and Schrijver, C.~J. and Springer, L.~A. and Stern, R.~A. and Tarbell, T.~D. and Wuelser, J.-P. and Wolfson, C.~J. and Yanari, C. and Bookbinder, J.~A. and Cheimets, P.~N. and Caldwell, D. and Deluca, E.~E. and Gates, R. and Golub, L. and Park, S. and Podgorski, W.~A. and Bush, R.~I. and Scherrer, P.~H. and Gummin, M.~A. and Smith, P. and Auker, G. and Jerram, P. and Pool, P. and Soufli, R. and Windt, D.~L. and Beardsley, S. and Clapp, M. and Lang, J. and Waltham, N.},
  title     = {The {Atmospheric Imaging Assembly (AIA)} on the {Solar Dynamics Observatory (SDO)}},
  journal   = {Sol. Phys.},
  volume    = {275},
  pages     = {17--40},
  year      = {2012},
  doi       = {10.1007/s11207-011-9776-8}
}

@article{mueller2020,
  author    = {M{\"u}ller, D. and {St. Cyr}, O.~C. and Zouganelis, I. and Gilbert, H.~R. and Marsden, R. and Nieves-Chinchilla, T. and Antonucci, E. and Auch{\`e}re, F. and Berghmans, D. and Horbury, T.~S. and Howard, R.~A. and Krucker, S. and Maksimovic, M. and Owen, C.~J. and Rochus, P. and Rodriguez-Pacheco, J. and Romoli, M. and Solanki, S.~K. and Bruno, R. and Carlsson, M. and Fludra, A. and Harra, L. and Hassler, D.~M. and Livi, S. and Louarn, P. and Peter, H. and Sch{\"u}hle, U. and Teriaca, L. and {del Toro Iniesta}, J.~C. and Wimmer-Schweingruber, R.~F. and Marsch, E. and Velli, M. and {De Groof}, A. and Walsh, A. and Williams, D.},
  title     = {The {Solar Orbiter} Mission---Science Overview},
  journal   = {Astron. Astrophys.},
  volume    = {642},
  pages     = {A1},
  year      = {2020},
  doi       = {10.1051/0004-6361/202038467}
}

@article{neupert1968,
  author    = {Neupert, W.~M.},
  title     = {Comparison of Solar {X}-Ray Line Emission with Microwave Emission during Flares},
  journal   = {Astrophys. J.},
  volume    = {153},
  pages     = {L59},
  year      = {1968},
  doi       = {10.1086/180220}
}

@article{rochus2020,
  author    = {Rochus, P. and Auch{\`e}re, F. and Berghmans, D. and Harra, L. and Schmutz, W. and Sch{\"u}hle, U. and Addison, P. and Appourchaux, T. and {Aznar Cuadrado}, R. and Baker, D. and Barbay, J. and Bates, D. and BenMoussa, A. and Bergmann, M. and Beurthe, C. and Borgo, B. and Bonte, K. and Bouzit, M. and Bradley, L. and B{\"u}chel, V. and Buchlin, E. and B{\"u}chner, J. and Cab{\'e}, F. and Cadiergues, L. and Chaigneau, M. and Chares, B. and {Choque Cortez}, C. and Coker, P. and Condamin, M. and Coumar, S. and Curdt, W. and Cutler, J. and Davies, D. and Davison, G. and Defise, J.-M. and {Del Zanna}, G. and Delmotte, F. and Delouille, V. and Dolla, L. and Dumesnil, C. and D{\"u}rig, F. and Enge, R. and Fran{\c{c}}ois, S. and Fourmond, J.-J. and Gillis, J.-M. and Giordanengo, B. and Gissot, S. and Green, L.~M. and Guerreiro, N. and Guilbaud, A. and Gyo, M. and Haberreiter, M. and Hafiz, A. and Hailey, M. and Halain, J.-P. and Hansotte, J. and Hecquet, C. and Heerlein, K. and Hellin, M.-L. and Hemsley, S. and Hermans, A. and Hervier, V. and Hochedez, J.-F. and Houbrechts, Y. and Ihsan, K. and Jacques, L. and J{\'e}r{\^o}me, A. and Jones, J. and Kahle, M. and Kennedy, T. and Klaproth, M. and Kolleck, M. and Koller, S. and Kotsialos, E. and Kraaikamp, E. and Langer, P. and Lawrenson, A. and {Le Clech'}, J.-C. and Lenaerts, C. and Liebecq, S. and Linder, D. and Long, D.~M. and Mampaey, B. and Markiewicz-Innes, D. and Marquet, B. and Marsch, E. and Matthews, S. and Mazy, E. and Mazzoli, A. and Meining, S. and Meltchakov, E. and Mercier, R. and Meyer, S. and Monecke, M. and Monfort, F. and Morinaud, G. and Moron, F. and Mountney, L. and M{\"u}ller, R. and Nicula, B. and Parenti, S. and Peter, H. and Pfiffner, D. and Philippon, A. and Phillips, I. and Plesseria, J.-Y. and Pylyser, E. and Rabecki, F. and Ravet-Krill, M.-F. and Rebellato, J. and Renotte, E. and Rodriguez, L. and Roose, S. and Rosin, J. and Rossi, L. and Roth, P. and Rouesnel, F. and Roulliay, M. and Rousseau, A. and Ruane, K. and Scanlan, J. and Schlatter, P. and Seaton, D.~B. and Silliman, K. and Smit, S. and Smith, P.~J. and Solanki, S.~K. and Spescha, M. and Spencer, A. and Stegen, K. and Stockman, Y. and Szwec, N. and Tamiatto, C. and Tandy, J. and Teriaca, L. and Theobald, C. and Tychon, I. and {van Driel-Gesztelyi}, L. and Verbeeck, C. and Vial, J.-C. and Werner, S. and West, M.~J. and Westwood, D. and Wiegelmann, T. and Willis, G. and Winter, B. and Zerr, A. and Zhang, X. and Zhukov, A.~N.},
  title     = {The {Solar Orbiter} {EUI} Instrument: The {Extreme Ultraviolet Imager}},
  journal   = {Astron. Astrophys.},
  volume    = {642},
  pages     = {A8},
  year      = {2020},
  doi       = {10.1051/0004-6361/201936663}
}

@article{sankara2017,
  author    = {Sankarasubramanian, K. and Sudhakar, M. and Nandi, A. and Ramadevi, M.~C. and Adoni, A.~A. and Kushwaha, A. and Agarwal, A. and Dey, A. and Joshi, B. and Singh, B. and Girish, V. and Tomar, I. and Majhi, K.~K. and {Kumar} and Olekar, M. and Bug, M. and Pala, M. and Thakur, M.~K. and Badagandi, R.~R. and Ravishankar, B.~T. and Garg, S. and Sitaramamurthy, N. and Sridhara, N. and Umapathy, C.~N. and Gupta, V.~K. and Agrawal, V.~K. and Yougandar, B.},
  title     = {{X}-Ray Spectrometers On-Board {Aditya-L1} for Solar Flare Studies},
  journal   = {Curr. Sci.},
  volume    = {113},
  pages     = {625--627},
  year      = {2017},
  doi       = {10.18520/cs/v113/i04/625-627}
}

@article{scherrer2012,
  author    = {Scherrer, P.~H. and Schou, J. and Bush, R.~I. and Kosovichev, A.~G. and Bogart, R.~S. and Hoeksema, J.~T. and Liu, Y. and Duvall, T.~L. and Zhao, J. and Title, A.~M. and Schrijver, C.~J. and Tarbell, T.~D. and Tomczyk, S.},
  title     = {The {Helioseismic and Magnetic Imager (HMI)} Investigation for the {Solar Dynamics Observatory (SDO)}},
  journal   = {Sol. Phys.},
  volume    = {275},
  pages     = {207--227},
  year      = {2012},
  doi       = {10.1007/s11207-011-9834-2}
}

@article{schrijver2007,
  author    = {Schrijver, C.~J.},
  title     = {A Characteristic Magnetic Field Pattern Associated with All Major Solar Flares and Its Use in Flare Forecasting},
  journal   = {Astrophys. J.},
  volume    = {655},
  pages     = {L117--L120},
  year      = {2007},
  doi       = {10.1086/511857}
}

@article{seaton2018,
  author    = {Seaton, D.~B. and Darnel, J.~M.},
  title     = {Observations of an Eruptive Solar Flare in the Extended {EUV} Solar Corona},
  journal   = {Astrophys. J. Lett.},
  volume    = {852},
  pages     = {L9},
  year      = {2018},
  doi       = {10.3847/2041-8213/aaa28e}
}

@article{tripathi2013apss,
  author    = {Tripathi, S.~C. and Khan, P.~A. and Aslam, A.~M. and Gwal, A.~K. and Purohit, P.~K. and Jain, R.},
  title     = {Investigation on Spectral Behavior of Solar Transients and Their Interrelationship},
  journal   = {Astrophys. Space Sci.},
  volume    = {347},
  pages     = {227--233},
  year      = {2013},
  doi       = {10.1007/s10509-013-1519-x}
}

@article{veronig2005,
  author    = {Veronig, A.~M. and Brown, J.~C. and Dennis, B.~R. and Schwartz, R.~A. and Sui, L. and Tolbert, A.~K.},
  title     = {Physics of the {Neupert} Effect: Estimates of the Effects of Source Energy, Mass Transport, and Geometry Using {RHESSI} and {GOES} Data},
  journal   = {Astrophys. J.},
  volume    = {621},
  pages     = {482--497},
  year      = {2005},
  doi       = {10.1086/427274}
}

@article{viall2012,
  author    = {Viall, N.~M. and Klimchuk, J.~A.},
  title     = {Evidence for Widespread Cooling in an Active Region Observed with the {SDO} {Atmospheric Imaging Assembly}},
  journal   = {Astrophys. J.},
  volume    = {753},
  pages     = {35},
  year      = {2012},
  doi       = {10.1088/0004-637X/753/1/35}
}

@article{white2005,
  author    = {White, S.~M. and Thomas, R.~J. and Schwartz, R.~A.},
  title     = {Updated Expressions for Determining Temperatures and Emission Measures from {GOES} Soft {X}-Ray Measurements},
  journal   = {Sol. Phys.},
  volume    = {227},
  pages     = {231--248},
  year      = {2005},
  doi       = {10.1007/s11207-005-2445-z}
}

@article{woods2012,
  author    = {Woods, T.~N. and Eparvier, F.~G. and Hock, R. and Jones, A.~R. and Woodraska, D. and Judge, D. and Didkovsky, L. and Lean, J. and Mariska, J. and Warren, H. and McMullin, D. and Chamberlin, P. and Berthiaume, G. and Bailey, S. and Fuller-Rowell, T. and Sojka, J. and Tobiska, W.~K. and Viereck, R.},
  title     = {{Extreme Ultraviolet Variability Experiment (EVE)} on the {Solar Dynamics Observatory (SDO)}: Overview of Science Objectives, Instrument Design, Data Products, and Model Developments},
  journal   = {Sol. Phys.},
  volume    = {275},
  pages     = {115--143},
  year      = {2012},
  doi       = {10.1007/s11207-009-9487-6}
}

@article{qiu2007,
  author    = {Qiu, J. and Hu, Q. and Howard, T.~A. and Yurchyshyn, V.~B.},
  title     = {On the Magnetic Flux Budget in Low-Corona Magnetic Reconnection and Interplanetary Coronal Mass Ejections},
  journal   = {Astrophys. J.},
  volume    = {659},
  pages     = {758--772},
  year      = {2007},
  doi       = {10.1086/512060}
}

@article{sun2012,
  author    = {Sun, X. and Hoeksema, J.~T. and Liu, Y. and Wiegelmann, T. and Hayashi, K. and Chen, Q. and Thalmann, J.},
  title     = {Evolution of Magnetic Field and Energy in a Major Eruptive Active Region Based on {SDO}/{HMI} Observation},
  journal   = {Astrophys. J.},
  volume    = {748},
  pages     = {77},
  year      = {2012},
  doi       = {10.1088/0004-637X/748/2/77}
}

@article{fletcher2011,
  author    = {Fletcher, L. and Dennis, B.~R. and Hudson, H.~S. and Krucker, S. and Phillips, K. and Veronig, A. and Battaglia, M. and Bone, L. and Caspi, A. and Chen, Q. and Gallagher, P. and Grigis, P.~T. and Ji, H. and Liu, W. and Milligan, R.~O. and Temmer, M.},
  title     = {An Observational Overview of Solar Flares},
  journal   = {Space Sci. Rev.},
  volume    = {159},
  pages     = {19--106},
  year      = {2011},
  doi       = {10.1007/s11214-010-9701-8}
}

@article{forbes1984,
  author    = {Forbes, T.~G. and Priest, E.~R.},
  title     = {Numerical Simulation of Reconnection in an Emerging Magnetic Flux Region},
  journal   = {Sol. Phys.},
  volume    = {94},
  pages     = {315--340},
  year      = {1984},
  doi       = {10.1007/BF00151321}
}

@article{cargill1995,
  author    = {Cargill, P.~J. and Mariska, J.~T. and Antiochos, S.~K.},
  title     = {Cooling of Solar Flare Plasmas. {I.} Theoretical Considerations},
  journal   = {Astrophys. J.},
  volume    = {439},
  pages     = {1034--1043},
  year      = {1995},
  doi       = {10.1086/175240}
}

@article{sturrock1966,
  author    = {Sturrock, P.~A.},
  title     = {Model of the High-Energy Phase of Solar Flares},
  journal   = {Nature},
  volume    = {211},
  pages     = {695--697},
  year      = {1966},
  doi       = {10.1038/211695a0}
}

@article{hirayama1974,
  author    = {Hirayama, T.},
  title     = {Theoretical Model of Flares and Prominences. {I:} Evaporating Flare Model},
  journal   = {Sol. Phys.},
  volume    = {34},
  pages     = {323--338},
  year      = {1974},
  doi       = {10.1007/BF00153671}
}

@article{priest2002,
  author    = {Priest, E.~R. and Forbes, T.~G.},
  title     = {The Magnetic Nature of Solar Flares},
  journal   = {Astron. Astrophys. Rev.},
  volume    = {10},
  pages     = {313--377},
  year      = {2002},
  doi       = {10.1007/s001590100013}
}

@article{shibata2011,
  author    = {Shibata, K. and Magara, T.},
  title     = {Solar Flares: Magnetohydrodynamic Processes},
  journal   = {Living Rev. Sol. Phys.},
  volume    = {8},
  pages     = {6},
  year      = {2011},
  doi       = {10.12942/lrsp-2011-6}
}

@article{milligan2006,
  author    = {Milligan, R.~O. and Gallagher, P.~T. and Mathioudakis, M. and Bloomfield, D.~S. and Keenan, F.~P. and Schwartz, R.~A.},
  title     = {{RHESSI} and {SOHO} {CDS} Observations of Explosive Chromospheric Evaporation},
  journal   = {Astrophys. J. Lett.},
  volume    = {638},
  pages     = {L117--L120},
  year      = {2006},
  doi       = {10.1086/500555}
}

@article{miklenic2007,
  author    = {Miklenic, C.~H. and Veronig, A.~M. and Vr{\v{s}}nak, B. and Hanslmeier, A.},
  title     = {Reconnection and Energy Release Rates in a Two-Ribbon Flare},
  journal   = {Astron. Astrophys.},
  volume    = {461},
  pages     = {697--706},
  year      = {2007},
  doi       = {10.1051/0004-6361:20065751}
}

@article{woods2011,
  author    = {Woods, T.~N. and Hock, R. and Eparvier, F.~G. and Jones, A.~R. and Chamberlin, P.~C. and Klimchuk, J.~A. and Didkovsky, L. and Judge, D. and Mariska, J.~T. and Warren, H.~P. and Schrijver, C.~J. and Webb, D.~F. and Bailey, S. and Tobiska, W.~K.},
  title     = {New Solar Extreme-Ultraviolet Irradiance Observations during Flares},
  journal   = {Astrophys. J.},
  volume    = {739},
  pages     = {59},
  year      = {2011},
  doi       = {10.1088/0004-637X/739/2/59}
}

@article{liu2013,
  author    = {Liu, K. and Zhang, J. and Wang, Y. and Cheng, X.},
  title     = {On the Origin of the Extreme-Ultraviolet Late Phase of Solar Flares},
  journal   = {Astrophys. J.},
  volume    = {768},
  pages     = {150},
  year      = {2013},
  doi       = {10.1088/0004-637X/768/2/150}
}

@article{sun2013,
  author    = {Sun, X. and Hoeksema, J.~T. and Liu, Y. and Aulanier, G. and Su, Y. and Hannah, I.~G. and Hock, R.~A.},
  title     = {Hot Spine Loops and the Nature of a Late-Phase Solar Flare},
  journal   = {Astrophys. J.},
  volume    = {778},
  pages     = {139},
  year      = {2013},
  doi       = {10.1088/0004-637X/778/2/139}
}

@article{dai2018,
  author    = {Dai, Y. and Ding, M.~D.},
  title     = {Probing the Production of Extreme-Ultraviolet Late-Phase Solar Flares Using the Model Enthalpy-Based Thermal Evolution of Loops},
  journal   = {Astrophys. J.},
  volume    = {857},
  pages     = {99},
  year      = {2018},
  doi       = {10.3847/1538-4357/aab898}
}

@article{antiochos1978,
  author    = {Antiochos, S.~K. and Sturrock, P.~A.},
  title     = {Evaporative Cooling of Flare Plasma},
  journal   = {Astrophys. J.},
  volume    = {220},
  pages     = {1137--1143},
  year      = {1978},
  doi       = {10.1086/155999}
}

@article{cargill2004,
  author    = {Cargill, P.~J. and Klimchuk, J.~A.},
  title     = {Nanoflare Heating of the Corona Revisited},
  journal   = {Astrophys. J.},
  volume    = {605},
  pages     = {911--920},
  year      = {2004},
  doi       = {10.1086/382526}
}

@article{kosovichev1998,
  author    = {Kosovichev, A.~G. and Zharkova, V.~V.},
  title     = {{X}-Ray Flare Sparks Quake Inside {Sun}},
  journal   = {Nature},
  volume    = {393},
  pages     = {317--318},
  year      = {1998},
  doi       = {10.1038/30629}
}

@article{donea1999,
  author    = {Donea, A.-C. and Braun, D.~C. and Lindsey, C.},
  title     = {Seismic Images of a Solar Flare},
  journal   = {Astrophys. J. Lett.},
  volume    = {513},
  pages     = {L143--L146},
  year      = {1999},
  doi       = {10.1086/311915}
}

@article{sudol2005,
  author    = {Sudol, J.~J. and Harvey, J.~W.},
  title     = {Longitudinal Magnetic Field Changes Accompanying Solar Flares},
  journal   = {Astrophys. J.},
  volume    = {635},
  pages     = {647--658},
  year      = {2005},
  doi       = {10.1086/497361}
}

@article{petrie2012,
  author    = {Petrie, G.~J.~D.},
  title     = {The Abrupt Changes in the Photospheric Magnetic and {Lorentz} Force Vectors During Six Major Neutral-Line Flares},
  journal   = {Astrophys. J.},
  volume    = {759},
  pages     = {50},
  year      = {2012},
  doi       = {10.1088/0004-637X/759/1/50}
}

@article{alvarado2012,
  author    = {Alvarado-G{\'o}mez, J.~D. and Buitrago-Casas, J.~C. and Mart{\'{\i}}nez-Oliveros, J.~C. and Lindsey, C. and Hudson, H. and Calvo-Mozo, B.},
  title     = {Magneto-Acoustic Energetics Study of the Seismically Active Flare of 15 {February} 2011},
  journal   = {Sol. Phys.},
  volume    = {280},
  pages     = {335--345},
  year      = {2012},
  doi       = {10.1007/s11207-012-0009-6}
}

@article{sharykin2015,
  author    = {Sharykin, I.~N. and Kosovichev, A.~G.},
  title     = {Dynamics of Electric Currents, Magnetic Field Topology, and Helioseismic Response of a Solar Flare},
  journal   = {Astrophys. J.},
  volume    = {808},
  pages     = {72},
  year      = {2015},
  doi       = {10.1088/0004-637X/808/1/72}
}

@article{aschwanden2015,
  author    = {Aschwanden, M.~J. and Boerner, P. and Ryan, D. and Caspi, A. and McTiernan, J.~M. and Warren, H.~P.},
  title     = {Global Energetics of Solar Flares. {II.} Thermal Energies},
  journal   = {Astrophys. J.},
  volume    = {802},
  pages     = {53},
  year      = {2015},
  doi       = {10.1088/0004-637X/802/1/53}
}

@article{veronig2002,
  author    = {Veronig, A. and Vr{\v{s}}nak, B. and Dennis, B.~R. and Temmer, M. and Hanslmeier, A. and Magdaleni{\'c}, J.},
  title     = {Investigation of the {Neupert} Effect in Solar Flares. {I.} Statistical Properties and the Evaporation Model},
  journal   = {Astron. Astrophys.},
  volume    = {392},
  pages     = {699--712},
  year      = {2002},
  doi       = {10.1051/0004-6361:20020947}
}

@article{babu2025,
  author    = {Babu, B.~S. and Kayshap, P. and Tripathi, S.~C.},
  title     = {Spectroscopic Diagnosis of a {B}-Class Flare and an Associated Filament Eruption},
  journal   = {Astrophys. Space Sci.},
  volume    = {370},
  pages     = {13},
  year      = {2025},
  doi       = {10.1007/s10509-025-04404-z}
}

@article{babu2024,
  author    = {Babu, B.~S. and Kayshap, P. and Tripathi, S.~C. and Jel{\'{\i}}nek, P. and Dwivedi, B.~N.},
  title     = {Spectroscopic Diagnostic of the Footpoints of the Cool Loops},
  journal   = {Mon. Not. R. Astron. Soc.},
  volume    = {528},
  pages     = {2474--2489},
  year      = {2024},
  doi       = {10.1093/mnras/stae166}
}

@article{babu2024surge,
  author    = {Babu, B.~S. and Kayshap, P. and Tripathi, S.~C.},
  title     = {Self-Absorption in Solar Surge as Observed by {IRIS}},
  journal   = {Astrophys. Space Sci.},
  volume    = {369},
  pages     = {61},
  year      = {2024},
  doi       = {10.1007/s10509-024-04323-5}
}

@article{kayshap2021,
  author    = {Kayshap, P. and {Singh Payal}, R. and Tripathi, S.~C. and Padhy, H.},
  title     = {Diagnostics of Homologous Solar-Surge Plasma as Observed by {IRIS} and {SDO}},
  journal   = {Mon. Not. R. Astron. Soc.},
  volume    = {505},
  pages     = {5311--5326},
  year      = {2021},
  doi       = {10.1093/mnras/stab1663}
}

@book{priest2000,
  author    = {Priest, E.~R. and Forbes, T.~G.},
  title     = {Magnetic Reconnection: {MHD} Theory and Applications},
  publisher = {Cambridge University Press},
  address   = {Cambridge},
  year      = {2000},
  isbn      = {978-0-521-48179-3},
  doi       = {10.1017/CBO9780511525087}
}

@article{aulanier2010,
  author    = {Aulanier, G. and T{\"o}r{\"o}k, T. and D{\'e}moulin, P. and DeLuca, E.~E.},
  title     = {Formation of Torus-Unstable Flux Ropes and Electric Currents in Erupting Sigmoids},
  journal   = {Astrophys. J.},
  volume    = {708},
  pages     = {314--333},
  year      = {2010},
  doi       = {10.1088/0004-637X/708/1/314}
}

@article{aulanier2012,
  author    = {Aulanier, G. and Janvier, M. and Schmieder, B.},
  title     = {The Standard Flare Model in Three Dimensions. {I.} Strong-to-Weak Shear Transition in Post-Flare Loops},
  journal   = {Astron. Astrophys.},
  volume    = {543},
  pages     = {A110},
  year      = {2012},
  doi       = {10.1051/0004-6361/201219311}
}

@article{janvier2013,
  author    = {Janvier, M. and Aulanier, G. and Pariat, E. and D{\'e}moulin, P.},
  title     = {The Standard Flare Model in Three Dimensions. {III.} Slip-Running Reconnection Properties},
  journal   = {Astron. Astrophys.},
  volume    = {555},
  pages     = {A77},
  year      = {2013},
  doi       = {10.1051/0004-6361/201321164}
}

@article{janvier2015,
  author    = {Janvier, M. and Aulanier, G. and D{\'e}moulin, P.},
  title     = {From Coronal Observations to {MHD} Simulations, the Building Blocks for {3D} Models of Solar Flares (Invited Review)},
  journal   = {Sol. Phys.},
  volume    = {290},
  pages     = {3425--3456},
  year      = {2015},
  doi       = {10.1007/s11207-015-0710-3}
}

@article{qiu2003,
  author    = {Qiu, J. and Gary, D.~E.},
  title     = {Flare-Related Magnetic Anomaly with a Sign Reversal},
  journal   = {Astrophys. J.},
  volume    = {599},
  pages     = {615--625},
  year      = {2003},
  doi       = {10.1086/379146}
}

@article{maurya2012,
  author    = {Maurya, R.~A. and Vemareddy, P. and Ambastha, A.},
  title     = {Velocity and Magnetic Transients Driven by the {X2.2} White-Light Flare of 2011 {February} 15 in {NOAA} 11158},
  journal   = {Astrophys. J.},
  volume    = {747},
  pages     = {134},
  year      = {2012},
  doi       = {10.1088/0004-637X/747/2/134}
}

@article{dennis1993,
  author    = {Dennis, B.~R. and Zarro, D.~M.},
  title     = {The {Neupert} Effect: What Can It Tell Us About the Impulsive and Gradual Phases of Solar Flares?},
  journal   = {Sol. Phys.},
  volume    = {146},
  pages     = {177--190},
  year      = {1993},
  doi       = {10.1007/BF00662178}
}

\end{document}